\documentclass[]{rAMF2e}
\usepackage[T1]{fontenc}
\usepackage{newtxtext}
\usepackage[libertine, vvarbb]{newtxmath}
\usepackage{bm}
\usepackage{booktabs}
\usepackage{array}
\usepackage{multirow}
\usepackage{float}

\usepackage{xcolor}
\usepackage{algpseudocode}
\usepackage{tikz}
\usepackage[colorlinks,citecolor=blue]{hyperref}

\newcommand*\diff{\mathop{}\!\kern0pt\mathrm{d}}
\newcommand{\T}{\mathsf{T}}

\newcommand{\Bl}{\mathrm{Black}}
\newcommand{\wm}{w^{\mathrm{mkt}}}

\algrenewcommand\algorithmicindent{1.2em}
\makeatletter\renewcommand\paragraph{\global\Dheadfalse\@startsection{paragraph}{4}{\z@}{24pt \@plus1pt minus1pt}{-6pt}{\paragraphfont}}\makeatother
\counterwithout{algorithm}{section}

\renewcommand\tablecaptionfont{\fontsize{8}{9}\selectfont\leftskip\tabledim\rightskip\tabledim}
\renewcommand\tablenumfont{\fontsize{8}{9}\selectfont\bfseries}
\newcommand{\fitwidth}[1]{\setbox0=\hbox{#1}\ifdim\wd0>\textwidth\centerline{\resizebox{\textwidth}{!}{\box0}}\else\centerline{\box0}\fi}
\graphicspath{{./}{compare/}}

\begin{document}
	\doi{}
	\issn{}  \issnp{}
	\jvol{00} \jnum{00} \jyear{2026}
	\def\jobtag{}
	\publisher{Unpublished}
	\jname{}

	\markboth{Fabien {Le Floc'h}}{Taming SANOS}

	\title{Taming SANOS: Calibration by Discrete Local Volatility}
	\author{Fabien {Le Floc'h}}
	\affil{}
	\date{\today}
	\received{v1.0 released December 2026}

\maketitle
\begin{abstract}
SANOS represents the risk-neutral distribution at each expiry as a mixture of lognormal kernels centred at fixed nodes. Calibrating its weights by a linear program under convex-order constraints produces sparse solutions whose density develops holes wherever active nodes are further apart than the kernel width, causing Dupire local volatility to explode beyond the quotes while remaining slow to solve. Generating the discrete weights instead via one implicit Fokker--Planck step per expiry with the lognormal kernel inside the calibration loop guarantees absence of static arbitrage by construction and reduces calibration to a small unconstrained least-squares problem. Making DLV reliable in practice requires a narrow kernel ($\eta=0.05$), a single fixed graded grid common to all expiries, cancellation-free out-of-the-money wing evaluation, and Andreasen--Huge time interpolation with a delayed start on the first interval to avoid both the wing blowup of SANOS linear price blending and the near-zero Dirac comb. On listed SPX options, DLV fits nearly all the quotes within their bid--ask spread, almost two orders of magnitude faster than the linear program, with smooth Dupire local volatilities and well-behaved PDE spot gammas.
\end{abstract}

\section{Introduction}
Pricing path-dependent equity derivatives under a local or stochastic local volatility model starts from an option surface free of static arbitrage, defined at every strike and expiry, and smooth enough for Dupire's formula \citep{Dupire1994}.

A simple nonparametric representation of the risk-neutral law at a single expiry models the forward-normalized asset as a mixture of lognormal densities centred at fixed positive nodes, sharing a common log-variance (the \emph{kernel variance}). Normalized option prices are then linear in the mixture weights, so calibration reduces to a linear program (LP), or a quadratic program under least squares \citep{LeFloch2018density}. SANOS \citep{SANOS2026} extends this construction to multiple expiries by coupling the discrete laws across maturities through linear convex-order constraints together with a non-decreasing kernel variance, guaranteeing absence of static arbitrage.

When calibrated by the LP, the discrete weights are the unknowns and the grid is the model. Because basic feasible solutions of an LP are sparse, many weights vanish. Wherever consecutive active nodes are further apart than the kernel width, the density develops holes and Dupire local volatility explodes. Widening the kernel fills those holes only at the cost of raising the implied-variance floor.

As noted in Section~3.2 of \citet{SANOS2026} following \citet{BuehlerRyskin2015}, discrete laws in convex order are equivalently generated by one implicit Euler step of the Fokker--Planck equation per expiry, driven by a nonnegative \emph{discrete local volatility} (DLV). This is the volatility interpolation of \citet{Andreasen2011}, written with exact forward preservation on non-uniform grids \citep{LeFloch2016pitfalls,Healy2023}. Without the LP, SANOS is thus Andreasen--Huge volatility interpolation convolved with a lognormal kernel: the unknowns are only a few local-volatility knot values per expiry, the implicit step populates all nodes smoothly while preserving arbitrage-freeness automatically, the grid is decoupled from the unknowns, and the wings follow from local-volatility extrapolation.

Turning this idea into a reliable method requires five practical ingredients. First, the kernel must remain inside the calibration loop because it lifts every option price. Second, a single fixed graded grid common to all expiries keeps node spacing below the kernel width near the money without regridding bias. Third, deep out-of-the-money calculations must avoid catastrophic cancellation. Fourth, between expiries, Andreasen--Huge time interpolation is preferable to SANOS mixture interpolation, whose Dupire local volatility blows up in the wings at the right limit of every expiry. Fifth, on the first interval $(0,T_1]$, the kernel must absorb its variance before the discrete law spreads, or the local volatility oscillates near the money. On a listed SPX option chain of $2320$ quotes, DLV fits $99.9\%$ of the quotes within the bid--ask spread in $0.11$\,s, against $91.6\%$ in $10$\,s for the published LP, and without far-wing local-volatility explosions.

Section~\ref{sec:setting} sets the notation and data, Section~\ref{sec:dlv} presents the DLV calibration and the role of the kernel, Section~\ref{sec:time} analyses time interpolation and the first interval, Section~\ref{sec:grid} covers the grid and far-wing numerics, Section~\ref{sec:results} compares DLV with the SANOS LP on benchmark surfaces, listed option chains, and SPX surfaces of 2025. Appendix~\ref{sec:app-proof} collects the arbitrage-freeness and monotonicity proofs, and Appendix~\ref{sec:app-lp} summarizes the SANOS LP and its fixes.

\section{Setting}\label{sec:setting}
\paragraph{The model.} Work in forward-normalized units $k=K/F(0,T)$ and $c=C/(P(0,T)\,F(0,T))$, where $F(0,T)$ is the forward and $P(0,T)$ the zero-coupon bond price. At each expiry $T_j$ ($0<T_1<\cdots<T_M$), SANOS models the normalized asset as $Z_j=X_jY_j$, where $X_j$ has discrete law $\sum_{i=1}^{N_j}q_j^i\delta_{x_j^i}$ on positive nodes $x_j^1<\cdots<x_j^{N_j}$, and $Y_j$ is an independent lognormal kernel with $\mathbb{E}[Y_j]=1$ and $\mathrm{Var}[\ln Y_j]=w_j>0$. The resulting normalized call price is
\begin{equation}
c_j(k)=\mathbb{E}\bigl[(Z_j-k)^+\bigr]=\sum_{i=1}^{N_j}q_j^i\,\Bl\left(x_j^i,k,w_j\right)\,,\qquad q_j^i\geq0\,,\quad\sum_iq_j^i=1\,,\quad\sum_iq_j^ix_j^i=1\,,\label{eqn:expirycurve}
\end{equation}
with $\Bl(x,k,w)=x\Phi(d_1)-k\Phi(d_2)$ and $d_{1,2}=(\ln(x/k)\pm w/2)/\sqrt w$. Out-of-the-money puts are priced directly as $\sum_iq_j^i\Bl^{p}(x_j^i,k,w_j)$ with $\Bl^p(x,k,w)=k\Phi(-d_2)-x\Phi(-d_1)$, which equals $c_j(k)-(1-k)$ by the two moment conditions without cancellation. If $q_j$ dominates $q_{j-1}$ in convex order and $w_j\geq w_{j-1}$, then $(Z_j)_{j=1}^M$ are the marginals of a martingale and the surface is free of static arbitrage \citep{SANOS2026}.

To set the scale of each slice, let $\sigma_j^{\mathrm{mkt}}(y)$ be the market implied volatility as a function of log-moneyness $y=\ln k$, linearly interpolated in $y$ between quotes and extrapolated flat beyond, and define the market total implied variance
\begin{equation}
\wm_j(y)=T_j\,\bigl(\sigma_j^{\mathrm{mkt}}(y)\bigr)^2\,,\label{eqn:wmkt}
\end{equation}
with at-the-money (ATM) total variance $\wm_j(0)$ and standard deviation $s_j=\sqrt{\wm_j(0)}$. The kernel variance is $w_j=\eta_j\wm_j(0)$ (made non-decreasing across expiries when needed), with kernel width $\sqrt{w_j}$.

\paragraph{Data and objective.} We use four SPX surfaces of 2026 ($17$ expiries from two weeks to ten years, about $900$ to $1000$ quotes after the cut below), the SPX surfaces of October 2024 and October 2010, the surface of \citet{Kahale2004}, an SSVI surface \citep{GatheralJacquier2014} with an inverted short end, EURTRY at three expiries, Vogt's SVI implied-volatility slice with butterfly arbitrage \citep[Example~3.1]{GatheralJacquier2014}, and six single smiles (AAPL at $1.59$ years and over earnings, the two $5$-year examples of \citet{Jackel2014}, SPX on 5 February 2018, TSLA at one month, SPXW at eight days; see also \citet{Healy2023}), together with $151$ SPX surfaces of 2025, up to 31 August. The SPX surfaces of 2025 and 2026 are implied volatilities preprocessed by the data provider, on a fixed grid of strikes without bid and ask, so their RMSE measures the distance to a prior model as much as to the market. We therefore add five listed option chains of December 2026, with their bid--ask spreads (Section~\ref{sec:chains}). On every data set, we keep the quotes with
\begin{equation}
|\ln k|\leq3\sqrt{\wm_j(0)}\label{eqn:cut}
\end{equation}
(at least three per expiry). Further out of the money, quoted implied volatilities largely reflect data-provider extrapolations rather than traded prices, and a one-tick quote beyond three standard deviations provides at best a coarse bound. The objective is the sum of the squared vega-weighted price errors, in volatility basis points (bp),
\begin{equation}
r_l=10^4\,\frac{\hat c(k_l)-c^{\mathrm{mkt}}_l}{\nu_l}\,,\label{eqn:res}
\end{equation}
with $\hat c$ the out-of-the-money model price and $\nu_l$ the Black vega of the quote. For the expiry call-price curve \eqref{eqn:expirycurve}, prices are linear in the weights, $\hat c=B_jq_j$, with
\begin{equation}
(B_j)_{li}=\begin{cases}\Bl\left(x_j^i,k_l,w_j\right)\,, & k_l\geq1\,,\\ \Bl^p\left(x_j^i,k_l,w_j\right)\,, & k_l<1\,,\end{cases}\label{eqn:Bj}
\end{equation}
the call above the forward and the put below. We report the RMSE of the implied volatility errors on all the quotes kept, in bp.

\paragraph{Measures.} TV is the total variation of the slope of the log-density of the standardized log-moneyness $\ln k/\sqrt{\wm_j(0)}$ on the quoted range, averaged over the expiries. It is about $6$ for a lognormal density on $\pm3$ standard deviations, and ripples add to it. We also count the local maxima of the density on the quoted range, summed over the expiries. For the local volatility, we compute Dupire's formula from the model prices,
\begin{equation}
\sigma_D^2(t,k)=\frac{2\,\partial_t\hat c(t,k)}{k^2\,\partial_{kk}c(t,k)}\,,\label{eqn:dupire}
\end{equation}
with $\partial_{kk}c$ the mixture density, and $\partial_t\hat c$ by central differences of relative step $10^{-4}$ on the out-of-the-money price (Section~\ref{sec:rounding}). We report its maximum at the first expiry beyond the quotes, on the quoted range extended by half its width on each side, and its average annual total variation in time over $[T_1,\min(5,T_M)]$ at $\ln k=\pm0.10$ (near-ATM behavior at $\ln k\in[-0.02,0.02]$ is reported separately in Table~\ref{tab:interp}).

\section{Calibration by discrete local volatility}\label{sec:dlv}
\subsection{One implicit step per expiry}
Let $y=\ln x$ and $(x_j^i)_{i=1,\ldots,N_j}$ the grid of the expiry $j$. The call prices $\bm c=(c(x_j^i))_i$ of the discrete random variable $X_j$ follow one implicit Euler step of Dupire's equation in $y$, $\partial_tc=\frac{1}{2}\sigma^2(\partial_{yy}c-\partial_yc)$, from $T_{j-1}$ to $T_j$:
\begin{equation}
A_j\,\bm c_j=\bar{\bm c}_{j-1}\,,\qquad A_j=I-(T_j-T_{j-1})\,G_j\,,\label{eqn:ah}
\end{equation}
with $\bar{\bm c}_{j-1}$ the call prices of $X_{j-1}$ at the new nodes, and $G_j$ the three-point discretization of $\frac{1}{2}\sigma_j^2(\kappa\,\partial_{yy}-\partial_y)$ on the non-uniform grid. With $h_-=y_i-y_{i-1}$, $h_+=y_{i+1}-y_i$,
\begin{equation}
(G_j\bm c)_i=\frac{(\sigma_j^i)^2}{2}\left[\frac{2\kappa_i}{h_-+h_+}\left(\frac{c_{i+1}-c_i}{h_+}-\frac{c_i-c_{i-1}}{h_-}\right)-\frac{c_{i+1}-c_{i-1}}{h_-+h_+}\right],\quad \kappa_i=\frac{e^{h_+}-e^{-h_-}}{2\left(\frac{e^{h_+}-1}{h_+}-\frac{1-e^{-h_-}}{h_-}\right)}\,,\label{eqn:G}
\end{equation}
and the first and last rows are zero (absorbing ends). The factor $\kappa_i$, $\frac{h}{2}\coth\frac{h}{2}$ on a uniform grid of step $h$, makes the operator exact on the forward: $G_j\bm1=G_j\bm x=\bm0$ \citep{LeFloch2016pitfalls,Healy2023}. The matrix $\mathbf C$ of the payoffs, $C_{i'i}=(x^i-x^{i'})^+$, then satisfies $A_j\mathbf C=\mathbf CA_j^\T$, and the prices \eqref{eqn:ah} are those of the weights
\begin{equation}
A_j^\T\,q_j=\bar q_{j-1}\,,\qquad \bar q_{j-1}=L_j\,q_{j-1}\,,\label{eqn:fp}
\end{equation}
the implicit step of the Fokker--Planck equation, a tridiagonal system solved by the Thomas algorithm in $O(N_j)$. Weights below zero at rounding level are set to zero. $L_j$ is the linear interpolation of the call prices of $X_{j-1}$ on the nodes of the expiry $j$: each weight $q_{j-1}^i$ at $x_{j-1}^i$ is split between the two nodes of grid $j$ around it, in proportions that keep its mean. This is the parameterization of Section~3.2 of \citet{SANOS2026}, $q_j=Q_{j|j-1}(\Sigma_j)L_{j|j-1}q_{j-1}$, written on a grid in log-strike with the exact forward. The grids, and their numbers of nodes $N_j$, may differ from one expiry to the next, and $L_j$ is then a matrix of size $N_j\times N_{j-1}$. In this paper, the grid is the same for all the expiries (Section~\ref{sec:grid}): $N_j=N$, $x_j^i=x^i$, and $L_j=I$ for $j\geq2$, so that $\bar q_{j-1}=q_{j-1}$. The recursion starts at $T_0=0$ from the point mass $X_0=1$, on the node of the grid at the forward, $x^{i_0}=1$ ($y=0$):
\begin{equation}
q_0=\bar q_0=\bm e_{i_0}=\left(\mathbb 1_{\{x^i=1\}}\right)_i\,,\qquad \bar{\bm c}_0=\left((1-x^i)^+\right)_i\,.\label{eqn:init}
\end{equation} If $1$ were not a node, with $x^i<1<x^{i+1}$, the point mass would be split between $x^i$ and $x^{i+1}$, with the weights $1-u$ and $u$, $u=(1-x^i)/(x^{i+1}-x^i)$, which keep the mean, and a spread of variance $u(1-u)(x^{i+1}-x^i)^2$ would be added before the first step, of the order of the kernel variance. The weights $q_j$, and hence the expiry call-price curve \eqref{eqn:expirycurve}, are functions of the discrete local volatilities $\sigma_j=(\sigma_j^i)_i$, $\sigma_j^i=\sigma_j(y_j^i)$, and of the previous expiries only.

\begin{proposition}[Absence of arbitrage]\label{prop:arb}
Assume that the grids satisfy $x_j^1\leq x_{j-1}^1$ and $x_j^{N_j}\geq x_{j-1}^{N_{j-1}}$, and that $w_1\leq w_2\leq\cdots$. Then for any $\sigma_j\geq0$, the weights $q_j$ are nonnegative, of sum one and mean one, and $q_j$ dominates $q_{j-1}$ in convex order. The surface \eqref{eqn:expirycurve} is free of butterfly and calendar spread arbitrage.
\end{proposition}
Proposition~\ref{prop:arb} is very similar to Theorems~3.1, 3.4 and~3.6 of \citet{SANOS2026}, after \citet{Andreasen2011} and \citet{BuehlerRyskin2015}, with the step in $\ln x$ instead of the strike, with the drift, on a non-uniform grid, and with the factor $\kappa$ of exponential fitting \citep{LeFloch2016pitfalls}, which keeps $A_j$ an $M$-matrix for any step. The proof is in Appendix~\ref{sec:app-proof}.

$L_j$ handles any pair of grids, but it adds variance to $X$ unless the grids are nested (Section~\ref{sec:grid}). No constraint is left on $\sigma_j$, except $\sigma_j\geq0$, and the calibration is an unconstrained least-squares problem in a few parameters.

\subsection{The kernel}\label{sec:kernel}
We take $\eta_j=\eta=0.05$ at every expiry, against $0.25$ in SANOS, with $w_j$ made non-decreasing in $j$. This choice is validated empirically in Section~\ref{sec:results}. Here we explain why $\eta$ must be small and what constrains it from below.

\paragraph{Not an interpolator.} Smoothing the discrete density with a kernel does not preserve the prices of the underlying discrete model. Since $Z_j=X_j Y_j$ with $\mathbb{E}[Y_j]=1$, $Z_j$ is a mean-preserving spread of $X_j$. By convexity of the call payoff and Jensen's inequality,
\begin{equation}
c_j(k)=\mathbb{E}\left[(X_jY_j-k)^+\right]\geq\mathbb{E}\left[(X_j-k)^+\right],\label{eqn:lift}
\end{equation}
at every strike, including the nodes, with strict inequality for all $k>0$ whenever $w_j>0$ and $X_j$ is non-degenerate \citep[Theorem~3.1]{SANOS2026}. Thus the kernel lifts prices everywhere rather than interpolating them. Applying Jensen's inequality to the convex map $x\mapsto\Bl(x,k,w_j)$ further gives $c_j(k)\geq\Bl(1,k,w_j)$, so $w_j$ is a hard floor on the implied total variance of the expiry call-price curve. On a finite grid, the outermost node with positive weight dominates each wing, and the implied total variance tends to $w_j$ in both tails.

Meanwhile, independence yields an exact decomposition of log-variances:
\begin{equation}
\mathrm{Var}[\ln Z_j]=\mathrm{Var}[\ln X_j]+w_j.\label{eqn:addvar}
\end{equation}
Near the money, implied total variance is close to log-variance. Writing $\sigma_{Z_j}$ and $\sigma_{X_j}$ for the at-the-money implied volatilities of $Z_j$ and $X_j$, respectively, gives
\begin{equation}
\sigma_{X_j}\approx\sigma_{Z_j}\sqrt{1-\eta}\approx\sigma_{Z_j}\left(1-\frac{\eta}{2}\right).\label{eqn:liftatm}
\end{equation}
The relative volatility lift is therefore about $\eta/2$: $2.5\%$ for $\eta=0.05$ ($0.5$ volatility points at $20\%$ volatility) versus roughly $13\%$ for $\eta=0.25$. Consequently, calibrating the discrete local volatility of $X$ directly to market quotes and applying the kernel afterwards would systematically overprice the surface. The kernel must stay inside the calibration loop, and the calibrated $\sigma_j$ lie below the local volatility of the smoothed surface.

\paragraph{Bounds on $\eta$.} The kernel variance balances two competing requirements.

From below, the kernel must smooth the discrete weights into a density suitable for Dupire's formula. In log-space $y=\ln x$, the lognormal kernel is a Gaussian of variance $w$ shifted by $-w/2$ (to preserve unit mean). For constant weights on a uniform grid of step $h$, the Poisson summation formula gives
\begin{equation}
\sum_{i\in\mathbb{Z}}\frac{1}{\sqrt{w}}\varphi\!\left(\frac{y-ih+w/2}{\sqrt{w}}\right)
=\frac{1}{h}\left(1+2\sum_{n\geq1}e^{-2\pi^2n^2w/h^2}\cos\frac{2\pi n(y+w/2)}{h}\right),\label{eqn:poisson}
\end{equation}
where $\varphi$ is the standard normal density. Grid-induced relative ripples have amplitude approximately $2e^{-2\pi^2w/h^2}$, which is $5\cdot10^{-9}$ for $h=\sqrt{w}$, $1.4\%$ for $h=2\sqrt{w}$, and $22\%$ for $h=3\sqrt{w}$. Taking $h_j\leq\sqrt{w_j}$ or equivalently,
\begin{equation*}
\eta\geq\frac{h_j^2}{\wm_j(0)},
\end{equation*}
effectively eliminates grid-induced oscillations (assuming the weights themselves vary smoothly across adjacent nodes). In the LP approach, the optimum leaves many weights at zero, so the relevant spacing is between active nodes rather than adjacent grid points, which forces $\eta$ upward to avoid holes in the density. With discrete local volatility, the grid is instead refined to track the kernel width ($h_j\leq\sqrt{w_j}$, Section~\ref{sec:grid}) and narrowing the kernel simply increases the number of nodes in proportion to $1/\sqrt{\eta}$.

From above, the variance floor $w_j$ and the lift in \eqref{eqn:liftatm} must remain compatible with the lowest quoted implied total variance at expiry $T_j$. In particular, $\eta$ must lie comfortably below the ratio of that minimum quoted variance to $\wm_j(0)$.

Finally, the overall width of the grid is dictated by the tails of $X$ (Section~\ref{sec:grid}), not by $\eta$. As $\eta\to0$, the surface reduces to the scheme of \citet{Andreasen2011} with the exact forward and piecewise linear call prices between nodes.

\subsection{Parameterization and fit}\label{sec:fit}
The discrete local volatility of the expiry $j$ is linear in $y$ between knots $\xi_1<\cdots<\xi_n$ placed uniformly on the quoted range of log-moneyness, one every $0.4$ at-the-money standard deviations $\sqrt{\wm_j(0)}$, at least four, at most half the number of quotes $N^q_j$, and flat beyond the outer knots, $4$ to $30$ parameters per expiry. When the rule gives at least $N^q_j/2$ knots, the quotes are sparse, and we place one knot at each quote instead, so that a few accurate quotes can be fitted exactly. A piecewise constant local volatility, as in \citet{Andreasen2011}, gave fits as accurate, but rougher densities and local volatilities, and needs more care at the jumps. Each knot value $\sigma_{j,m}=\sigma_j(\xi_m)\in[\sigma_{\min},\sigma_{\max}]$, with $\sigma_{\min}=0.01\sqrt{\wm_j(0)/T_j}$ and $\sigma_{\max}=10$, is the image of an unbounded parameter $p_m$,
\begin{equation}
\sigma_{j,m}=\sigma_{\min}+\frac{\sigma_{\max}-\sigma_{\min}}{2}\left(1+\frac{p_m}{\sqrt{1+p_m^2}}\right).\label{eqn:box}
\end{equation}

Expiry by expiry, we minimize the penalized least-squares objective over the unbounded knot parameters $\bm p=(p_1,\ldots,p_n)$,
\begin{equation}
\min_{\bm p}\;\sum_{l=1}^{N^q_j}r_l^2+\sum_{m=2}^{n-1}\Bigl(10^4\lambda\bigl(\sigma_{j,m+1}-2\sigma_{j,m}+\sigma_{j,m-1}\bigr)\Bigr)^2+\sum_{l=1}^{N^q_{j+1}}(r'_l)^2\,,\label{eqn:dlvobj}
\end{equation}
where $r_l$ are the vega-weighted price errors \eqref{eqn:res} of $\hat c=B_jq_j(\sigma_j)$ with $B_j$ in \eqref{eqn:Bj} (built once per expiry so each evaluation is a tridiagonal solve and one matrix--vector product), $\lambda=10^{-3}$ trades $1$\,bp of fit error against $10$ volatility points of second difference, and the third sum (omitted at $j=M$) is a one-step-ahead \emph{calendar penalty}:
\begin{equation}
r'_l=10^4\,\frac{\max\left(\hat c(k'_l)-c^{\mathrm{mkt}}_{j+1,l},0\right)}{\nu'_l}\,,\label{eqn:calpen}
\end{equation}
at the quotes $k'_l$ of expiry $j+1$ with Black vegas $\nu'_l$. By Proposition~\ref{prop:arb}, no $\sigma_{j+1}\geq0$ can bring the next expiry's call-price curve below $\hat c$. A wing fitted above the next market prices thus leaves no room to the next expiry, which then cannot be fitted without calendar arbitrage. This occurs whenever steep short-end wings precede flatter, wider-strike longer wings (such as on Kahal\'e's surface or post-event smiles) or under raw calendar arbitrage (as on the 2026 SPX surfaces). The penalty is zero when there is room, and remains inactive on clean surfaces (e.g., on $148$ of the $151$ SPX surfaces of 2025). We minimize by Levenberg--Marquardt with damping $\mu\,\mathrm{diag}(J^\T J)$, from $\mu=10^{-3}$, divided by $3$ after a successful step and multiplied by $4$ after a failed one, stopping when the relative decrease of the objective is below $10^{-12}$ or after $200$ iterations. Differentiating $A_j^\T q_j=\bar q_{j-1}$ in \eqref{eqn:fp} with respect to each knot parameter $p_m$ yields the analytic sensitivities
\begin{equation}
A_j^\T \frac{\partial q_j}{\partial p_m} = -\left(\frac{\partial A_j^\T}{\partial p_m}\right) q_j\,,\qquad m=1,\ldots,n\,,\label{eqn:jac}
\end{equation}
where $\partial_{p_m} A_j^\T$ is tridiagonal and non-zero only on grid nodes in the support of the $m$-th piecewise-linear basis function. A single Thomas $LU$ factorization of $A_j^\T$ is thus reused to solve for $q_j$ and all $n$ columns $\partial_{p_m}q_j$, giving $\partial_{p_m}\hat c=B_j(\partial_{p_m}q_j)$ roughly $2.3\times$ faster than forward automatic differentiation. Let $\Delta T_j=T_j-T_{j-1}$, $\Delta w_j=w_j-w_{j-1}$ and $\Delta w^{\mathrm{mkt}}_j=w^{\mathrm{mkt}}_j-w^{\mathrm{mkt}}_{j-1}$ the increments of the interval, with $w_0=\wm_0=0$. The starts at the knots are
\begin{equation}
\begin{aligned}
\sigma^{\mathrm{fwd}}_{j,m}&=\sqrt{\max\left(\Delta w^{\mathrm{mkt}}_j(\xi_m)-\Delta w_j,\ \tfrac15\Delta w^{\mathrm{mkt}}_j(\xi_m),\ 0.02^2\,\Delta T_j\right)/\Delta T_j}\,,\\
\sigma^{\mathrm{flat}}_{j,m}&=\sqrt{\max\left(\Delta\wm_j(0)-\Delta w_j,\ \tfrac15\Delta\wm_j(0)\right)/\Delta T_j}\,,\\
\sigma^{\mathrm{prev}}_{j,m}&=\sigma_{j-1}(\xi_m)\,,\quad j\geq2\,.
\end{aligned}\label{eqn:starts}
\end{equation}
By \eqref{eqn:addvar}, the discrete step $X_j$ must supply the incremental market variance not already carried by the kernel, $\Delta\wm_j(\xi_m)-\Delta w_j$. The heuristic floors in \eqref{eqn:starts} only safeguard the Levenberg--Marquardt starting point and do not enter the objective: $\frac15\Delta\wm_j$ keeps the initial volatility scaled to the market when $\Delta w_j$ nearly exhausts $\Delta\wm_j$, while $0.02^2\Delta T_j$ ($2\%$ annualized volatility) keeps $\sigma^{\mathrm{fwd}}_{j,m}$ safely above $\sigma_{\min}$ when quotes exhibit non-positive forward variance ($\Delta\wm_j\leq0$), avoiding the vanishing-gradient boundary of \eqref{eqn:box}. Thus $\sigma^{\mathrm{fwd}}$ approximates the forward local volatility across strikes, while $\sigma^{\mathrm{flat}}$ uses its ATM level and $\sigma^{\mathrm{prev}}$ continues the previous expiry. On its own, $\sigma^{\mathrm{fwd}}$ matches the best of the three starts on all $17$ benchmark surfaces and $148$ of the $151$ SPX surfaces of 2025 (at most $4$\,bp worse on the remaining three), whereas $\sigma^{\mathrm{flat}}$ or $\sigma^{\mathrm{prev}}$ alone misses the inverted short end of SSVI by $200$\,bp. We keep the best of the three for robustness.

\section{Time interpolation}\label{sec:time}
Calibration determines the model call-price curves at the expiries $T_1,\ldots,T_M$ only. Between expiries, Dupire's formula~\eqref{eqn:dupire} requires both $c(t,k)$ and $\partial_tc(t,k)$.

\subsection{Two interpolations}\label{sec:between}
Let $\wm(t,0)$ denote the continuous-time ATM total variance over $[0,T_M]$, obtained by applying a monotonicity-preserving cubic Hermite interpolation scheme (e.g., PCHIP \citep{FritschCarlson1980}, Hyman \citep{Hyman1983}, or Huynh \citep{Huynh1993}) to the data points $(0,0)$ and $(T_j,\wm_j(0))$. By construction, the interpolant satisfies $\wm(T_j,0)=\wm_j(0)$ and $\partial_t\wm(t,0)\geq 0$.

\paragraph{SANOS mixture interpolation.}
A priori, the interpolation of \citet{SANOS2026} is very attractive: it uses only the calibrated expiry laws $(x_j,q_j,w_j)$, makes no reference to the discrete local volatilities $\sigma_j$ or the regridding map $L_j$, is continuous at every expiry for arbitrary grids, and matches the prescribed ATM total variance curve $\wm(t,0)$. Writing $M_j(k;w)=\sum_iq_j^i\Bl(x_j^i,k,w)$ with $M_0(k;w)=\Bl(1,k,w)$,
\begin{equation}
\begin{aligned}
c(t,k)&=\bigl(1-\alpha_j(t)\bigr)M_{j-1}\bigl(k;w(t)\bigr)+\alpha_j(t)\,M_j\bigl(k;w(t)\bigr)\,,\\
\alpha_j(t)&=\frac{\Bl\bigl(1,1,\wm(t,0)\bigr)-\Bl\bigl(1,1,\wm_{j-1}(0)\bigr)}{\Bl\bigl(1,1,\wm_j(0)\bigr)-\Bl\bigl(1,1,\wm_{j-1}(0)\bigr)}\,,\qquad
w(t)=\bigl(1-\alpha_j(t)\bigr)w_{j-1}+\alpha_j(t)w_j\,,
\end{aligned}\label{eqn:mix}
\end{equation}
where $\Bl(1,1,v)=1-2\Phi(-\tfrac12\sqrt v)$. Since $\alpha_j'\geq0$, $w'=(w_j-w_{j-1})\alpha_j'\geq0$, and $M_j\geq M_{j-1}$,
\begin{equation}
\partial_tc=\alpha_j'(t)(M_j-M_{j-1})+w'(t)\Bigl((1-\alpha_j)\partial_wM_{j-1}+\alpha_j\partial_wM_j\Bigr)\geq0\,.\label{eqn:mixdt}
\end{equation}

\begin{figure}[!htbp]
\centering
\includegraphics[width=\textwidth]{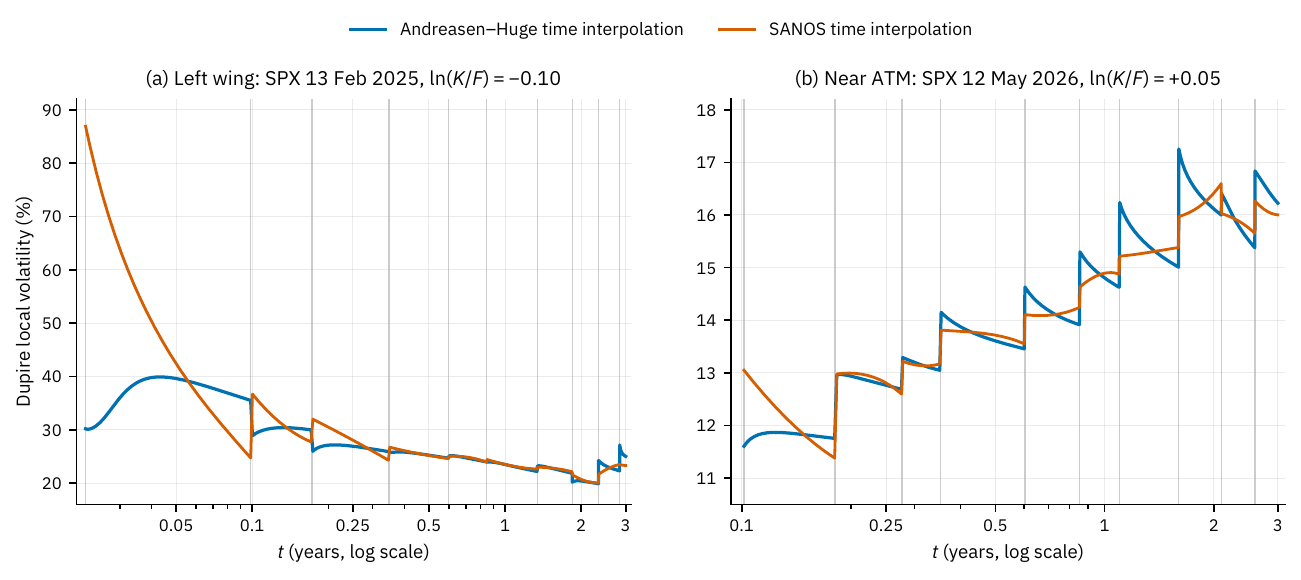}
\caption{Dupire local volatility of the DLV fit ($\eta=0.05$) from just after $T_1$ to three years under SANOS \eqref{eqn:mixdt} and Andreasen--Huge \eqref{eqn:ahstep} time interpolation (vertical lines mark expiries). (a) Left wing ($\ln k=-0.10$, SPX 13 Feb 2025): SANOS spikes at early expiry junctions ($86.9\%$ vs.\ $30.2\%$ at $T_1^+$). (b) Near ATM ($\ln k=+0.05$, SPX 12 May 2026): AH exhibits a mild single-step sawtooth at longer expiries where SANOS is smoother.}
\label{fig:time}
\end{figure}

\paragraph{Andreasen--Huge (AH) interpolation.}
For $T_{j-1}<t\leq T_j$ and any non-decreasing clock $\tau(t)$ from $0$ to $\Delta T_j=T_j-T_{j-1}$ (by default $\tau(t)=t-T_{j-1}$), let $A(t)=I-\tau(t)G_j$, with $w(t)$ the monotone cubic Hermite interpolation of $(T_j,w_j)$ on $[T_1,T_M]$ (modified on $(0,T_1]$ in Section~\ref{sec:first}):\footnote{Piecewise linear interpolation of $w(t)$ in $t$ is a simpler, local alternative that is more consistent with AH's piecewise-constant $\sigma_j$ per interval and yields virtually identical results for $\eta=0.05$.}
\begin{equation}
A(t)^\T q(t)=\bar q_{j-1}\,,\qquad \bm c(t)=A(t)^{-1}\bar{\bm c}_{j-1}\,,\qquad
c(t,k)=\sum_{i=1}^{N_j}q^i(t)\,\Bl\bigl(x_j^i,k,w(t)\bigr)\,.\label{eqn:ahstep}
\end{equation}
Because $A(t)^{-1}$ commutes with $G_j$ and $\tau(t)G_j^\T q(t)=q(t)-\bar q_{j-1}$,
\begin{equation}
\begin{aligned}
\partial_t\bm c&=\tau'(t)A(t)^{-1}G_j\bm c(t)\geq0\,,\\
\partial_tq&=\frac{\tau'(t)}{\tau(t)}A(t)^{-\T}\bigl(q(t)-\bar q_{j-1}\bigr)\,,\qquad
\partial_tq(T_{j-1}^+)=\tau'(T_{j-1}^+)G_j^\T\bar q_{j-1}\,.
\end{aligned}\label{eqn:ahdt}
\end{equation}
By Lemma~\ref{lem:global-mono} (Appendix~\ref{sec:lemma-proof}), $c(t,k)$ is globally non-decreasing in $t$, and continuous at $T_{j-1}$ on nested grids (non-nested grids per expiry produce upward price jumps of up to $20\%$, see Section~\ref{sec:grid}). Figure~\ref{fig:time} illustrates the resulting Dupire local volatilities of both interpolations across time on two SPX DLV fits.

Using an $\alpha_j$-based clock $\tau(t)=\alpha_j(t)\Delta T_j$ preserves arbitrage-freeness and AH's bounded right limit $\tau'(T_{j-1}^+)\sigma_j^2(k)$. For $j\geq2$, it can align the ATM term structure with $\wm(t,0)$, but one scalar clock cannot eliminate the single-step sawtooth across all strikes. On $(0,T_1]$, $\Bl(1,1,v)\sim\sqrt{v/(2\pi)}$ gives $\alpha_1(t)\sim\sqrt{t/T_1}$ and $\tau'(0^+)=\infty$, spreading $X$ faster while $w(t)$ is still narrow.

\subsection{Tail mismatch and local-volatility PDE stability}\label{sec:compare}
Far-wing local-volatility spikes where the density is negligible ($p(t,y)\ll10^{-8}$) do not affect PDE prices (AH has them at graded-grid holes, see Table~\ref{tab:pde}). A local-volatility PDE fails when $\sigma_D$ explodes in the moderately far wing, where density still carries price weight and diffusion propagates the error inward.

\begin{figure}[!htbp]
\centering
\includegraphics[width=\textwidth]{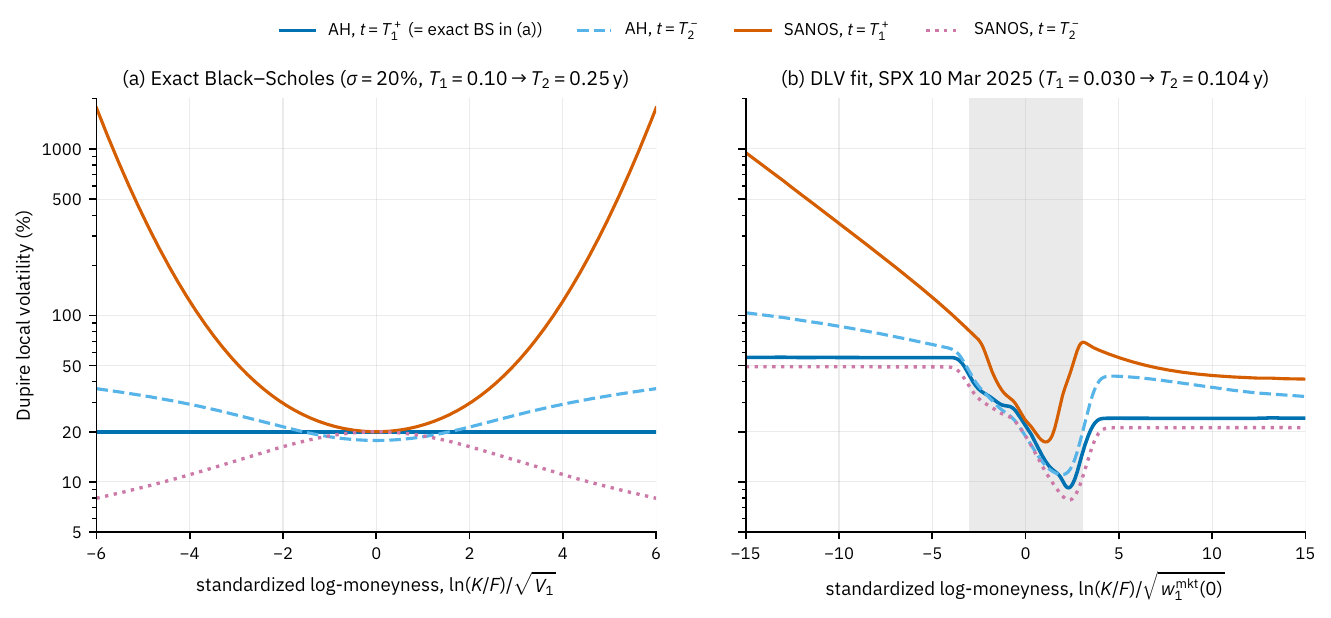}
\caption{Dupire local volatility at the start ($T_1^+$) and end ($T_2^-$) of an interval under AH and SANOS time interpolation. (a) Exact Black--Scholes continuum ($\sigma=20\%$, no grid): AH at $T_1^+$ recovers exact flat $20\%$ and stays mild at $T_2^-$, whereas SANOS linear price blending blows up to $+\infty$ at $T_1^+$ and drops toward $0$ at $T_2^-$ in both wings. (b) Real DLV fit (SPX 10 Mar 2025, $\pm3\,\text{sd}$ quotes shaded): AH stays flat and bounded at $T_1^+$ \eqref{eqn:ahright} while SANOS diverges exponentially \eqref{eqn:mixdiv}.}
\label{fig:tailmismatch}
\end{figure}

\paragraph{Tail mismatch at every expiry $T_{j-1}^+$.}
Letting $t\downarrow T_{j-1}$ ($\alpha_j\downarrow0$) in \eqref{eqn:mixdt} and applying the Black heat identity $2\partial_wM_{j-1}=k^2\partial_{kk}M_{j-1}$ gives, for every interval $j\geq1$,
\begin{equation}
\sigma_D^2(T_{j-1}^+,k)
=\frac{2\alpha_j'(T_{j-1}^+)\,\bigl(M_j^{\mathrm{OTM}}(k;w_{j-1})-M_{j-1}^{\mathrm{OTM}}(k;w_{j-1})\bigr)}{k^2\,\partial_{kk}M_{j-1}(k;w_{j-1})}+w'(T_{j-1}^+)\,,\label{eqn:mixright}
\end{equation}
where $M_j^{\mathrm{OTM}}$ is the call ($k\geq1$) or put ($k<1$) price ($M_j-M_{j-1}=M_j^p-M_{j-1}^p$ by put--call parity). In the wings, the numerator is governed by the heavier tail of expiry $T_j$, whereas the denominator is governed by the lighter tail of $T_{j-1}$. This mismatch is a continuum property of linear price blending, not a grid artefact:
\begin{itemize}
\item \textbf{Black--Scholes continuum (no grid):} blending two exact slices $\Bl(1,k,V_{j-1})$ and $\Bl(1,k,V_j)$ ($V_{j-1}<V_j$) yields
\begin{equation}
\sigma_D^2(T_{j-1}^+,e^y)\asymp y^{-2}\exp\!\left[\frac{y^2}{2}\!\left(\frac{1}{V_{j-1}}-\frac{1}{V_j}\right)\right]\longrightarrow\infty\qquad(|y|\to\infty)\,.\label{eqn:mixbs}
\end{equation}
\item \textbf{DLV exponential tails:} for log-densities $p_j(y)\asymp e^{-a_j|y|}$ ($a_1>a_2>\cdots>0$, with $a_j>1$ for $y>0$), both $M_j^{\mathrm{OTM}}(e^y;w)$ and $k^2\partial_{kk}M_j(e^y;w)$ scale as $e^{y-a_j|y|}$ with ratio $\to[a_j(a_j\pm1)]^{-1}$ ($+$ left, $-$ right), so the $e^y$ factor cancels and leaves an exponential blowup at every expiry:
\begin{equation}
\text{SANOS:}\quad
\sigma_D^2(T_{j-1}^+,e^y)\asymp
\begin{cases}
e^{y^2/(2w_1)+y/2-a_1|y|}\,, & j=1\text{ (at }t^{\star+}\text{, Gaussian }M_0\text{ vs.\ exponential }M_1\text{)}\,,\\[3pt]
e^{(a_{j-1}-a_j)|y|}\,, & j\geq2\text{ (exponential }M_{j-1}\text{ vs.\ heavier }M_j\text{)}\,.
\end{cases}\label{eqn:mixdiv}
\end{equation}
\end{itemize}
Moreover, on $(0,T_1]$, once $M_0$ becomes negligible in the wings, \eqref{eqn:mixdt} reduces to
\begin{equation}
\sigma_D^2(t,k)\approx\frac{2\alpha_1'(t)}{\alpha_1(t)}\,\frac{M_1^{\mathrm{OTM}}(k;w(t))}{k^2\,\partial_{kk}M_1(k;w(t))}+w'(t)\,,\label{eqn:mixsing}
\end{equation}
which diverges as $t\downarrow0$ via $\alpha_1'/\alpha_1\to\infty$ (and between discrete nodes as $w(t)\downarrow0$). By contrast, AH applies the local stencil $G_j$ directly to $\bar{\bm c}_{j-1}$, keeping numerator and denominator on the same tail rate $e^{y-a_{j-1}|y|}$ (Figure~\ref{fig:tailmismatch}):
\begin{equation}
\text{AH:}\quad
\partial_t\bm c(T_{j-1}^+)=G_j\bar{\bm c}_{j-1}
\quad\Longrightarrow\quad
\sigma_D^2(T_{j-1}^+,k)\approx\sigma_j^2(k)\,.\label{eqn:ahright}
\end{equation}
Even inside the quoted range on 13~Feb~2025 ($\ln k=-0.10$, $t=T_1^+$), SANOS jumps to $86.9\%$ against $30.2\%$ for AH.

\paragraph{Consequences for a Dupire PDE.}
Repricing the calibrated surface in a forward TR-BDF2 Dupire PDE \citep{LeFloch2014trbdf2} with simple uniform time steps per sub-interval (cap $10^6\%$, graded grid $\pm12$, delayed start on $(0,T_1]$) separates the two interpolations sharply:
\begin{itemize}
\item \textbf{Without post-processing, SANOS collapses:} under simple uniform time steps at cap $10^6\%$, SANOS drops $62\%$ of finite quote IVs on 10~Mar~2025 ($347$\,bp RMSE, $1751$\,bp max at $s_1/10$, see Table~\ref{tab:first}). Concentrating time steps near $0$ and $t^\star$ on a $\sqrt{t}$-grid\footnote{On a sub-interval $[a,b]$ with $n$ steps, uniform spacing in $\sqrt{t-a}$ sets $t_m=a+(b-a)(m/n)^2$ ($m=0,\ldots,n$), shrinking the initial step near $a$ where $\sigma_D$ jumps or diverges.} mitigates the $t^{\star+}$ shock, but \eqref{eqn:mixright}--\eqref{eqn:mixdiv} still leave errors up to $52.9$\,bp (10~Mar~2025), $228.8$\,bp (12~May~2026), and $7484$\,bp (13~Feb~2025, where finite IVs vanish beyond $3.84$\,y).
 \item \textbf{Post-processing SANOS with a $\pm4\,\text{sd}$ flat cutoff:} Restricting the evaluation of SANOS local volatility to $|y|\leq4\sqrt{\wm_j(0)}$ and using flat extrapolation beyond this range (Section~\ref{sec:extrap}) keeps all quotes finite under a $10^6\%$ volatility cap. However, with simple uniform time steps, pricing errors remain substantial: the RMSE decreases from $57.4$ to $8.58$ to $2.23$\,bp, while the maximum error reaches $34.9$\,bp at $s_1/40$ on 10~Mar (Table~\ref{tab:first}). This is because \eqref{eqn:mixsing} exhibits a $1/\sqrt{t-t^\star}$ singularity immediately after $t^\star$, within the region $|y|\leq4s_1$. Introducing additional time steps concentrated near $t^\star$ on a $\sqrt{t}$ scale reduces the 10~Mar $s_1/40$ error to $1.26$\,bp (with a maximum of $9.61$\,bp) and maintains the 13~Feb $s_1/10$ error at $1.70$\,bp (with a maximum of $13.1$\,bp). Nevertheless, repricing errors still plateau at roughly an order of magnitude above AH, while ATM spot gamma remains close to twice its Black value (Table~\ref{tab:first}).
\item \textbf{AH needs neither cap, cutoff, nor step concentration:} under simple uniform time steps at cap $10^6\%$, AH delayed start converges cleanly at second order ($1.75\to0.44\to0.11$\,bp on 10~Mar in Table~\ref{tab:first}), invariant to the cap ($10^3\%$ vs.\ $10^6\%$) and virtually unaffected by $\sqrt{t}$-concentrated steps ($0.12$\,bp on 10~Mar, $0.04$--$0.12$\,bp across all three dates in Table~\ref{tab:pde}).
\end{itemize}
On synthetic SSVI ($\rho=-0.7$, $\psi(\theta)=1.5\,\theta^{-1/2}(1+\theta)^{-1/2}$, nine expiries in $[0.02,5]$\,y, $\theta(t)$ linear), both interpolations agree beyond $0.25$\,y, while AH is closer on short intervals ($21$ vs.\ $37$\,bp): a convex mixture of distributions of different variances has fatter tails than a diffused marginal, inflating SANOS between-expiry wings. We therefore adopt AH for DLV. SANOS time interpolation is usable in a high-cap local-volatility PDE only with both wing truncation and $\sqrt{t}$-concentrated time steps near $t^\star$.

\subsection{The first interval}\label{sec:first}
\begin{figure}[!htbp]
\centering
\includegraphics[width=\textwidth]{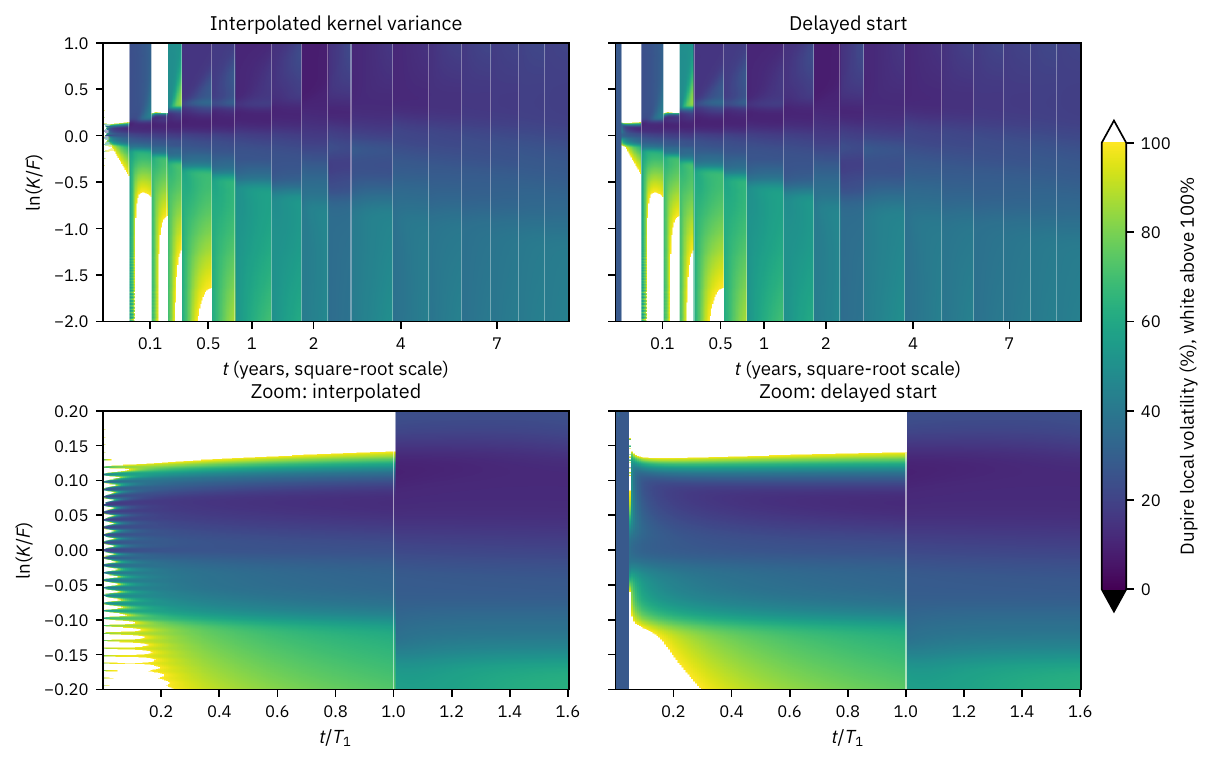}
\caption{Dupire local volatility of the DLV fit (AH interpolation, SPX 10 Mar 2025, graded grid $\pm12$): interpolated kernel variance and delayed start \eqref{eqn:delayed} (white above $100\%$).}
\label{fig:heat}
\end{figure}

With either interpolation, $(0,T_1]$ requires care. If $w(t)$ grows smoothly from $0$ to $w_1$ across $[0,T_1]$ while mass already occupies neighbouring nodes $x^{i_0\pm1}$, then $\sqrt{w(t)}\ll h\approx\sqrt{w_1}$ for $t\ll T_1$. By \eqref{eqn:poisson}, the smoothed density breaks into a Dirac comb at the nodes and $\sigma_D$ oscillates near the money (Figure~\ref{fig:heat}, left). Classic payoff smoothing alters $q_1$, while adjusting only the path of $(q(t),w(t))$ on $(0,T_1]$ keeps all calibrated expiry laws exact.

Let $t^\star=\eta_1T_1$ with $\eta_1=w_1/V_1$ and $V_1=\wm_1(0)$.

\paragraph{Delayed start.}
The kernel variance grows to $w_1$ on $[0,t^\star]$ while $X$ stays at the forward ($q=\bm e_{i_0}$). Once $\sqrt{w_1}\approx h$, the discrete law evolves on $(t^\star,T_1]$ in the rescaled clock $\tau(t)=T_1(t-t^\star)/(T_1-t^\star)$. For AH,
\begin{equation}
c(t,k)=\begin{cases}
\Bl\bigl(1,k,w_1\,t/t^\star\bigr)\,, & 0\leq t\leq t^\star\,,\\[3pt]
\sum_iq^i(\tau)\,\Bl(x^i,k,w_1)\,,\qquad \bigl(I-\tau G_1\bigr)^\T q(\tau)=\bm e_{i_0}\,, & t^\star<t\leq T_1\,.
\end{cases}\label{eqn:delayed}
\end{equation}
For SANOS, the second phase blends $\Bl(1,k,w_1)$ and $M_1(k;w_1)$:
\begin{equation}
c_{\mathrm{S}}(t,k)=\begin{cases}
\Bl\bigl(1,k,w_1\,t/t^\star\bigr)\,, & 0\leq t\leq t^\star\,,\\[3pt]
\bigl(1-\alpha_1(\tau)\bigr)\Bl(1,k,w_1)+\alpha_1(\tau)M_1(k;w_1)\,, & t^\star<t\leq T_1\,,
\end{cases}\label{eqn:sanosdelayed}
\end{equation}
with $\alpha_1(\tau)=\bigl[\Bl(1,1,\widehat V_1(\tau))-\Bl(1,1,w_1)\bigr]/\bigl[\Bl(1,1,V_1)-\Bl(1,1,w_1)\bigr]$ and $\widehat V_1(\tau)=w_1+(1-w_1/V_1)\wm(\tau,0)$. Appendix~\ref{sec:app-delayed} proves continuity and calendar monotonicity of~\eqref{eqn:delayed}. A genuine drawback of \eqref{eqn:delayed}--\eqref{eqn:sanosdelayed} is that both impose a completely flat implied-volatility smile (at $\sigma_D=\sqrt{V_1/T_1}$, with zero skew) throughout $[0,t^\star]$: while $t^\star=\eta_1T_1$ is about $0.5$ day on 10~Mar~2025 ($T_1=11$ days, $\eta_1=0.05$), whenever $T_1$ exceeds $20$ days (or under SANOS's $\eta_1=0.25$), $t^\star$ exceeds one day, so very short-dated implied volatilities queried inside $[0,t^\star]$ (e.g., $1$-day options) are unrealistically flat.


\paragraph{The no-comb constraint.}
Unfortunately, there is no clean remedy within fixed-grid lognormal-kernel interpolation from $(1-k)^+$ to $M_1(k;w_1)$: a flat initial window is structurally unavoidable. Near the forward, the smoothed density $p(t,y)$ develops a trough at $y=\pm h/2$ unless the central Gaussian dominates the neighbour contributions there, which requires
\begin{equation}
q^{i_0\pm1}(t)\lesssim e^{-h^2/(2w(t))}\qquad\text{while }w(t)\ll h^2\,.\label{eqn:nocomb}
\end{equation}
Any fixed-grid lognormal-kernel path satisfying \eqref{eqn:nocomb} keeps $c(t,k)$ exponentially close to $\Bl(1,k,w(t))$ until $w(t)\sim h^2$. Within this class, delayed start is therefore necessary for a comb-free local volatility and smooth spot gamma. The only ways to shorten or remove $[0,t^\star]$ without departing from AH are shrinking $\eta_1$ (reducing $t^\star=\eta_1T_1$ at the cost of a finer near-money grid $h\approx\sqrt{\eta_1V_1}$) or dropping the kernel on $(0,T_1]$ in favour of multi-step continuous AH diffusion.

\begin{figure}[!htbp]
\centering
\includegraphics[width=\textwidth]{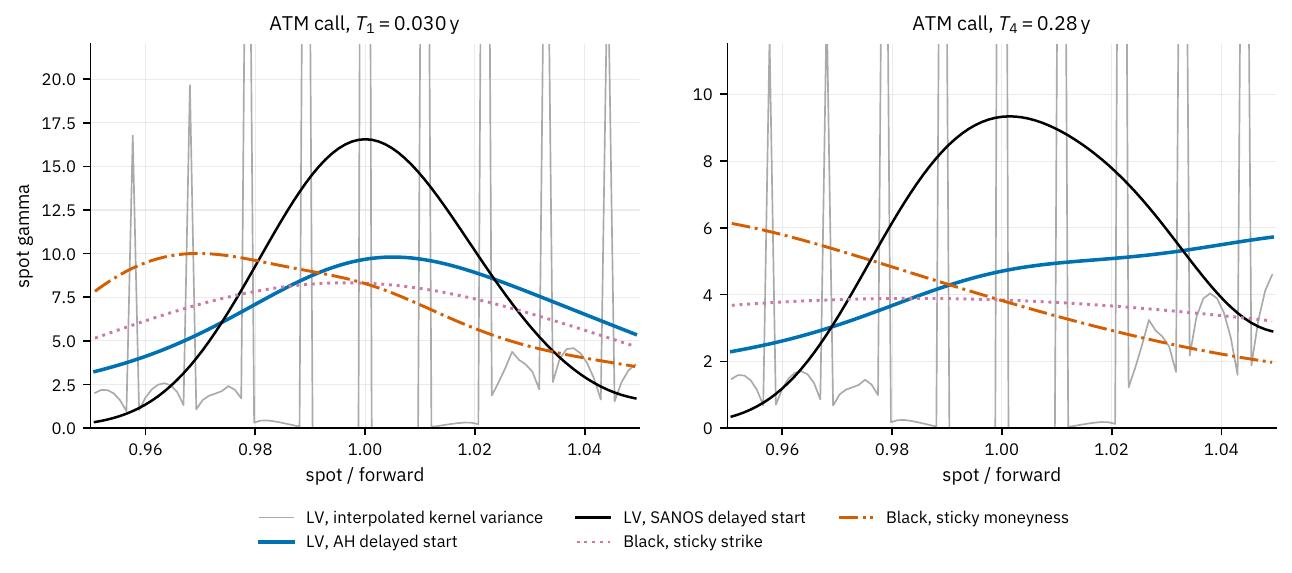}
\caption{Backward-PDE spot gamma of ATM calls at $T_1=0.030$ and $T_4=0.28$\,y (DLV fit, SPX 10 Mar 2025) against $S/F$ (the Dirac-comb spikes of interpolated kernel variance leave the plot).}
\label{fig:gamma}
\end{figure}

\paragraph{PDE accuracy and spot gamma.}
We test both Dupire PDEs on 10~Mar~2025 (sinh grid on $[\ln0.001,\ln100]$, cell-averaged payoff~\citep{Pooley2003}, TR-BDF2 \citep{LeFloch2014trbdf2} with simple uniform time steps by default, plus $\sqrt{t}$-concentrated steps near $0$ and $t^\star$ to show their impact): the \emph{forward Dupire PDE} reprices all expiries and strikes in one sweep (as required when calibrating stochastic local volatility), while the \emph{backward Dupire PDE} prices a fixed-strike option back to $t=0$ and yields spot gamma by differentiating twice in spot (as required for classical local-volatility exotics and hedging). Table~\ref{tab:first} and Figure~\ref{fig:gamma} summarize the results on the same DLV fit:
\begin{itemize}
\item \textbf{AH delayed start} removes the comb, achieves clean second-order forward-PDE convergence under simple uniform time steps independent of the cap ($10^3\%$ vs.\ $10^6\%$), and produces identical smooth backward-PDE spot gamma close to Black with or without $\sqrt{t}$-step concentration.
\item \textbf{SANOS time interpolation (delayed start)} under simple uniform time steps stays reasonable only behind an artificial $10^3\%$ cap (and even then degrades at $s_1/40$), collapses at cap $10^6\%$, and still shows $34.9$\,bp max error with a $\pm4\,\text{sd}$ cutoff unless $\sqrt{t}$-concentrated steps are added near $t^\star$. Even with both fixes (or splining on $\pm3$--$4\,\text{sd}$), backward-PDE ATM gamma remains near twice Black because $\Bl(1,k,w_1)$ (width $\sqrt{w_1}\approx0.22\,s_1$) carves a narrow local-volatility well inside $|y|\leq0.5\,s_1$.
\end{itemize}
Table~\ref{tab:interp} summarizes the overall trade-offs between the two time interpolations.

\begin{table}[!htbp]
\centering
\caption{First interval of the same DLV fit (SPX 10 Mar 2025, graded grid $\pm12$) under AH and SANOS time interpolation: forward Dupire PDE repricing (cap in parentheses: $10^3\%$ vs.\ $10^6\%$) and backward Dupire PDE spot gamma ($s_1/40$ and $s_1/20$ for uniform-step rows). Default rows use simple uniform time steps per sub-interval. Rows marked ``$\sqrt{t}$-steps'' concentrate steps near $0$ and $t^\star$ via $t_m=a+(b-a)(m/n)^2$. Implied-volatility errors (bp) against the surface at all $17$ expiry quotes ($^\dagger$only $344/913$ finite) and at interval midpoints within $\pm3$ standard deviations, for central steps $s_1/10,s_1/20,s_1/40$ ($s_1=\sqrt{\wm_1(0)}$).}
\label{tab:first}
{\footnotesize\setlength{\tabcolsep}{4pt}\fitwidth{\begin{tabular}{lrrrrrrrr}
\toprule
 & \multicolumn{3}{c}{Quotes, RMSE (max)} & \multicolumn{3}{c}{Mid-interval, RMSE} & \multicolumn{2}{c}{Gamma at $F$}\\
\cmidrule(lr){2-4}\cmidrule(lr){5-7}\cmidrule(lr){8-9}
First interval (cap in parentheses) & $s_1/10$ & $s_1/20$ & $s_1/40$ & $s_1/10$ & $s_1/20$ & $s_1/40$ & $T_1$ & $T_4$\\
\midrule
AH, delayed start ($10^3\%$) & 1.72 (25.4) & 0.44 (6.49) & 0.11 (1.60) & 3.19 & 0.83 & 0.22 & 9.67 & 4.70\\
AH, delayed start ($10^6\%$) & 1.75 (25.4) & 0.44 (6.49) & 0.11 (1.60) & 3.24 & 0.83 & 0.22 & 9.67 & 4.70\\
AH, delayed start ($10^6\%$), $\sqrt{t}$-steps & 1.70 (25.5) & 0.43 (6.61) & 0.12 (1.71) & 3.12 & 0.76 & 0.18 & 9.68 & 4.70\\
AH, interpolated kernel variance ($10^3\%$), $\sqrt{t}$-steps & 5.70 (98.0) & 0.79 (13.3) & 0.11 (1.70) & 10.5 & 1.47 & 0.22 & 125 & 60.9\\
\midrule
SANOS, delayed start ($10^3\%$) & 2.39 (28.6) & 0.31 (2.83) & 0.46 (10.9) & 3.34 & 0.28 & 0.73 & 16.6 & 9.49\\
SANOS, delayed start ($10^6\%$) & 347 (1751)$^\dagger$ & & & 224 & & & & \\
SANOS, delayed start, $\pm4$\,sd cutoff ($10^6\%$) & 57.4 (739) & 8.58 (114) & 2.23 (34.9) & 105 & 18.2 & 4.95 & 16.9 & 10.1\\
SANOS, delayed start ($10^6\%$), $\sqrt{t}$-steps & & & 4.18 (52.9) & & & 45.5 & & \\
SANOS, delayed start, $\pm4$\,sd cutoff ($10^6\%$), $\sqrt{t}$-steps & 3.30 (50.8) & 1.35 (11.6) & 1.26 (9.61) & 5.56 & 4.68 & 4.89 & 16.6 & 9.31\\
SANOS, interpolated kernel variance ($10^3\%$), $\sqrt{t}$-steps & 22.6 (147) & 15.1 (100) & 10.5 (105) & 16.7 & 13.5 & 10.7 & & \\
\midrule
LV, total variance linear in $t$ & & & & & & & 8.14 & 3.88\\
Black, sticky strike & & & & & & & 8.31 & 3.84\\
Black, sticky moneyness & & & & & & & 8.28 & 3.82\\
\bottomrule
\end{tabular}
 }}
\end{table}

\begin{table}[!htbp]
\centering
\caption{Comparison of the two time interpolations applied to the same DLV fit (with delayed start on $(0,T_1]$). Time variation of $\sigma_D$: median over nine multi-expiry surfaces at $\ln k\in\{-0.02,0,0.02\}$ and $\ln k=\pm0.10$. SSVI: short-interval RMSE. Backward-PDE gamma: 10 Mar 2025 (Black: $8.3,3.8$). Forward PDE: cap $10^6\%$ across three dates without wing truncation.}
\label{tab:interp}
{\footnotesize\fitwidth{\begin{tabular}{lll}
\toprule
& SANOS time interp. & AH time interp.\\
\midrule
Needs & expiry laws $(x_j,q_j,w_j)$ only & $\sigma_j$ and the grid\\
ATM term structure & choice of $\wm(t,0)$ & set by the step\\
Continuity at expiries & any grids & nested grids\\
Time variation, ATM / wing & $0.03$ / $0.11$ & $0.09$ (sawtooth) / $0.07$\\
SSVI, short intervals & $37$\,bp & $21$\,bp\\
Right limit $T_{j-1}^+$, wings & unbounded for all $j\geq1$, \eqref{eqn:mixright}--\eqref{eqn:mixdiv} & bounded, \eqref{eqn:ahright}\\
Gamma, $T_1$ and $T_4$ & $16.6$ and $9.3$ (even with $\pm4\,\text{sd}$ cutoff) & $9.7$ and $4.7$\\
PDE, cap $10^6\%$ (raw) & max $53$--$7484$\,bp (drops IVs on 13 Feb) & unchanged ($0.04$--$0.12$\,bp RMSE)\\
PDE, $\pm4\,\text{sd}$ flat cutoff & needs $\sqrt{t}$-steps near $t^\star$ as well & not required (works with uniform steps)\\
\bottomrule
\end{tabular}}}
\end{table}

\section{The grid and the far wings}\label{sec:grid}
\subsection{A numerical grid}
Because DLV decouples the calibration unknowns from the discretization, the grid can be chosen purely for numerical accuracy at $O(N)$ cost per step. To keep calibration accurate and local volatilities well behaved, the grid should satisfy three properties:
\begin{itemize}
\item \textbf{No regridding bias or price jumps:} unless grids are nested across expiries, $L_j$ splits any weight at $x\in(x^i,x^{i+1})$ onto $x^i$ and $x^{i+1}$ in mean-preserving proportions $(1-u,u)$, adding variance $u(1-u)h^2$ ($h^2/6$ on average) that $\sigma_j\geq0$ cannot undo. A non-nested graded grid per expiry is $1.6\times$ faster on the 2025 SPX corpus, but introduces upward AH price jumps of up to $20\%$ at expiries and departs by up to $44$\,bp from the converged surface on long-dated SPX smiles.
\item \textbf{Common outer boundaries:} because the first and last rows of $G_j$ in \eqref{eqn:G} are absorbing, any probability mass diffusing past the boundary of an earlier expiry piles up at its outer node instead of decaying smoothly. If a later expiry extends the grid further out, that boundary pile-up becomes an artificial mass spike inside the new domain (missing the exponential tail beyond it), distorting later-expiry local volatilities from $4$--$6$ standard deviations outward.
\item \textbf{Spacing bounded by the kernel width:} by \eqref{eqn:poisson}, grid-induced density ripples stay below $5\cdot10^{-9}$ whenever the local log-strike spacing satisfies $h(y)\leq\sqrt{w_j}$ on the active domain of expiry $j$.
\end{itemize}

We satisfy all three properties with a single fixed graded grid common to all expiries ($L_j=I$). With $s_j=\sqrt{\wm_j(0)}$ and $l_0=u_0=0$, define the cumulative active domain $[l_j,u_j]$ in log-moneyness $y=\ln x$ by
\begin{equation}
l_j=\min\!\bigl(l_{j-1},\,-12s_j,\,y_{j,\min}^{\mathrm{mkt}}-2s_j\bigr)\,,\qquad
u_j=\max\!\bigl(u_{j-1},\,12s_j,\,y_{j,\max}^{\mathrm{mkt}}+2s_j\bigr)\,,\label{eqn:griddom}
\end{equation}
where $y_{j,\min}^{\mathrm{mkt}}$ and $y_{j,\max}^{\mathrm{mkt}}$ are the outer quoted log-strikes of expiry $T_j$. Starting from $y_0=0$ and stepping outward on the positive side with initial step $\delta_0=\sqrt{w_1}$ until reaching $u_M$, we advance $y_{m+1}=y_m+\delta_{m+1}$ using
\begin{equation}
\delta_{m+1}=\min\!\bigl(\sqrt{w_{j(y_m)}},\,1.1\,\delta_m\bigr)\,,\qquad
j(y_m)=\min\bigl\{j\in\{1,\ldots,M\} : y_m+\tfrac12\delta_m\leq u_j\bigr\}\,,\label{eqn:gridstep}
\end{equation}
and symmetrically on the negative side using $-l_j$. Because $w_j$ is non-decreasing, every expiry $j$ has spacing $h(y)\leq\sqrt{w_j}$ across $[l_j,u_j]$ while requiring only $360$--$450$ nodes on SPX (versus $750$--$4000$ for a uniform grid of step $\sqrt{w_1}$ over $[l_M,u_M]$).

\begin{figure}[!htbp]
\centering
\includegraphics[width=\textwidth]{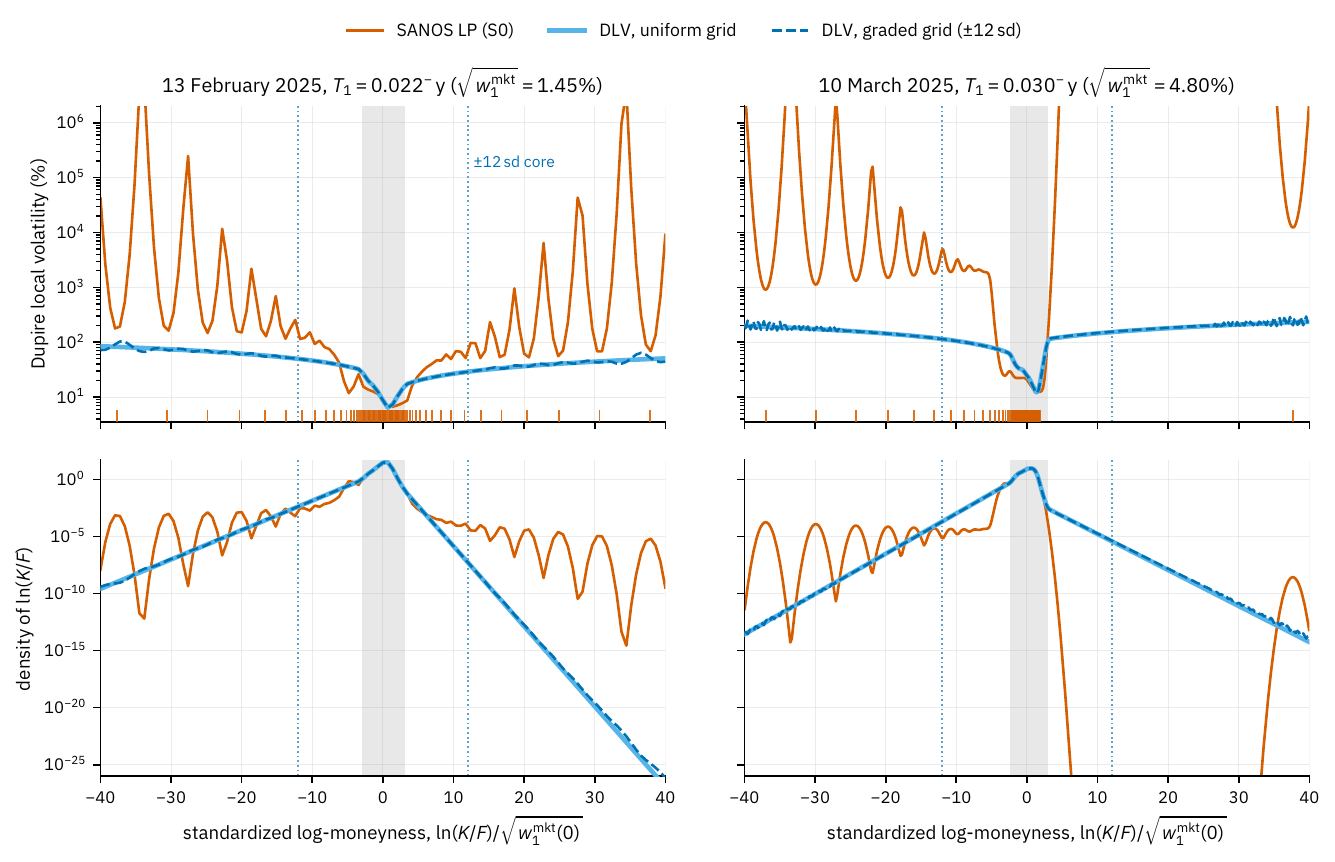}
\caption{Dupire local volatility (top, in percent, log scale) and density of $\ln k$ (bottom) at the left limit of the first expiry $T_1^-$ against standardized log-moneyness $\ln(K/F)/\sqrt{\wm_1(0)}\in[-40,40]$, SPX on 13 February and 10 March 2025 (quoted range within $\pm3\,\text{sd}$ shaded, $\pm12\,\text{sd}$ graded-grid core dotted). Compares SANOS LP (S0) with $\eta=0.25$ (LP nodes marked at bottom of top panels) with DLV ($\eta=0.05$) on a uniform grid ($\frac12\sqrt{w_1}$) and the $\pm12$ graded grid. At $T_1^-$, SANOS time interpolation is bounded in the wings, so S0's spikes come entirely from the LP calibration's density holes.}
\label{fig:booklv}
\end{figure}

\paragraph{Tails and wings.} Why $\pm12$ standard deviations in \eqref{eqn:griddom}? Far from the money, one implicit step from a point mass solves $(1-\frac{1}{2}\sigma^2\Delta t\,\partial_{yy})p=\delta$, up to the drift, whose solution is the Laplace density $p(y)\propto e^{-\sqrt2|y|/(\sigma\sqrt{\Delta t})}$. The tails of $X$ are therefore exponential in log-moneyness, of rate $\sqrt2$ per standard deviation of the step: a factor $10^{-7}$ is reached at $12$ standard deviations, and $10^{-16}$ at $16\ln10/\sqrt2\approx26$. Convolving several steps and the Gaussian kernel preserves exponential tails. Consequently, a $\pm12s_j$ core absorbs only $O(10^{-7})$ mass at its outer edge and keeps boundary distortion away from the wings: expanding \eqref{eqn:griddom} to $\pm30s_j$ ($900$--$1100$ nodes) changes quoted IVs by $<0.1$\,bp and local volatility at $8\,\text{sd}$ by $<1.5\%$ while doubling runtime, whereas shrinking to $\pm8s_j$ distorts local volatility at $8\,\text{sd}$ by $50$--$65\%$. Outside $[l_j,u_j]$, the graded grid is coarser than $\sqrt{w_j}$, so expiry $j$'s far-wing local volatility develops density holes like an LP grid (Figure~\ref{fig:booklv}), but only where density is already negligible.

A density of exponential tails in $y$, $p(y)\sim e^{-a|y|}$, is a power law in strike, with moments $\mathbb{E}[Z^{1+\beta}]$ finite for $\beta<a-1$ only. By the moment formula of \citet{Lee2004}, the implied total variance is then asymptotically linear in log-moneyness, of slope $2-4(\sqrt{\beta^{*2}+\beta^*}-\beta^*)$ with $\beta^*=a-1$, small for the large rates of short expiries and larger at long ones. A flat discrete local volatility beyond the quotes is thus an arbitrage-free form of the usual linear extrapolation of the implied variance, with a slope set by the outer local volatility. This is unlike the LP of SANOS, where the implied variance falls back to the kernel floor $w_j$ in both wings.

At the left limit of $T_1$, the Andreasen--Huge time interpolation gives the local volatility of a single implicit step from the point mass. Its density has the exponential tails above, but its time derivative decays more slowly in the wings, and the local volatility grows like the square root of the number of standard deviations. With the SANOS time interpolation, the out-of-the-money prices and the density near $T_1$ are both those of $M_1$, and the local volatility at the left limit tends to a constant in the far wings, $19.6\%$ on the same date and grid, but at the cost of \eqref{eqn:mixsing} at the start of the interval. Neither matters for the prices, where the density is below $10^{-8}$.

\subsection{Rounding in the far wings}\label{sec:rounding}
A naive implementation working exclusively in call prices suffers catastrophic cancellation in double precision: even on a fine uniform grid, the implied density plateaus near $10^{-12}$ beyond the quotes and Dupire local volatility spuriously climbs above $10^3\%$. Three simple precautions remove these artefacts:
\begin{enumerate}
\item \textbf{Direct regridding of weights:} when grids differ across expiries, forming $L_j$ via second differences of linearly interpolated call prices subtracts $O(1)$ quantities and wipes out tail weights below $10^{-14}$. Splitting each weight directly onto the two surrounding nodes in mean-preserving proportions defines the same operator using only nonnegative terms and preserves relative accuracy in the tails.
\item \textbf{Direct put pricing:} computing a deep out-of-the-money put by put--call parity, $c(k)-(1-k)$, inherits the $O(10^{-16})$ absolute rounding error of the $O(1)$ call price. Out-of-the-money puts should be evaluated directly via $\Bl^p$ in \eqref{eqn:Bj}.
\item \textbf{Out-of-the-money time derivatives:} in \eqref{eqn:dupire}, differentiating deep in-the-money call prices (whether by finite differences $c(t+\Delta t,k)-c(t-\Delta t,k)$ or via \eqref{eqn:ahdt}) leaves rounding noise that explodes when divided by a tail density of $10^{-20}$. Evaluating $\partial_t\hat c$ on out-of-the-money prices removes this cancellation (for both DLV and LP surfaces).
\end{enumerate}
With these precautions, the density decays linearly on a logarithmic scale past $10^{-30}$, and on a uniform grid finer than the kernel the first-expiry local volatility on 13 February 2025 stays smooth deep in the wing, rising gently from $110\%$ at $\ln k=-1$ to $188\%$ at $\ln k=-3$ (Figure~\ref{fig:booklv}).

\paragraph{Holes beyond the fine-grid core.} The explosion of SANOS LP (S0) local volatility right beyond the quotes in Figure~\ref{fig:booklv} is neither rounding nor a time-interpolation artefact (at the left limit $T_1^-$, SANOS time interpolation is bounded in the wings): it comes from the LP calibration itself, whose sparse weights and coarse tail nodes leave $20$-order-of-magnitude density holes immediately past $\pm3\,\text{sd}$. On 10~Mar~2025, S0 already spikes to $8.5\times10^3\%$ inside $\pm4\,\text{sd}$ (vs.\ $120\%$ for DLV), so a $\pm4\,\text{sd}$ flat local-volatility cutoff cannot rescue S0 in a Dupire PDE, on top of S0's $5$--$40$\,bp quote misfit and collapsing wings (Figure~\ref{fig:smiles}). By contrast, DLV on the graded grid stays smooth well past the quotes (within $15\%$ of the uniform grid out to $\pm34\,\text{sd}$ of $T_1$ on 13~Feb~2025) and oscillates only where the density is already below $10^{-8}$ (left) and $10^{-13}$ (right). Table~\ref{tab:pde} confirms that these far-wing holes do not affect a forward Dupire PDE: the $\pm12$ and $\pm30$ graded grids give identical repricing errors (to $0.01$\,bp) at quotes, midpoints, and $3$--$6\,\text{sd}$, while local volatility caps of $10^3\%$, $10^4\%$, and $10^6\%$ change AH errors by at most $0.03$\,bp. 

\begin{table}[!htbp]
\centering
\caption{Forward Dupire PDE repricing (central step $s_1/40$, $6001$ nodes, AH delayed start) of the DLV fit on the $\pm12$ and $\pm30$ graded grids: IV errors (bp), PDE runtime (doubled on $\pm30$ by evaluating $\sigma_D$ on more nodes), and fraction of PDE points exceeding $1000\%$. Raising the cap from $10^3\%$ to $10^6\%$ changes AH errors by at most $0.03$\,bp, and simple uniform time steps give virtually identical errors (Table~\ref{tab:first}).}
\label{tab:pde}
{\footnotesize\setlength{\tabcolsep}{4pt}\fitwidth{\begin{tabular}{llrrrrrr}
\toprule
Date & Grid & Nodes & PDE (s) & Quotes, RMSE (max) & Mid-interval & 3 to 6 sd, RMSE (max) & LV above $1000\%$\\
\midrule
13 Feb 2025 & graded $\pm12$ & 453 & 65 & 0.04 (0.37) & 0.04 & 0.24 (1.57) & $3.9\%$\\
 & graded $\pm30$ & 1115 & 133 & 0.04 (0.37) & 0.04 & 0.24 (1.57) & $1.2\%$\\
10 Mar 2025 & graded $\pm12$ & 363 & 61 & 0.12 (1.71) & 0.18 & 0.68 (3.09) & $2.3\%$\\
 & graded $\pm30$ & 899 & 123 & 0.12 (1.71) & 0.18 & 0.68 (3.09) & $0.3\%$\\
12 May 2026 & graded $\pm12$ & 363 & 61 & 0.05 (0.55) & 0.07 & 0.22 (1.02) & $1.6\%$\\
 & graded $\pm30$ & 901 & 124 & 0.05 (0.55) & 0.07 & 0.22 (1.02) & $0.1\%$\\
\bottomrule
\end{tabular}
 }}
\end{table}

\subsection{Extrapolation for Dupire's formula}\label{sec:extrap}
For Monte Carlo or PDE pricing far beyond the quotes, a smooth, bounded local volatility matters more than exact prices of unquoted options. We recommend cutting quotes at $\pm3$ standard deviations \eqref{eqn:cut} and extrapolating the Dupire local volatility flat beyond the fine-grid core or quoted range: this slightly alters deep-wing prices while keeping the local volatility bounded and implied variance asymptotically linear.

\section{Results}\label{sec:results}
We compare SANOS as published, the LP of Appendix~\ref{sec:app-lp} with $\eta=0.25$ and nodes at the quoted strikes (configuration S0), with the DLV calibration of Section~\ref{sec:dlv}, with $\eta=0.05$, the graded grid of Section~\ref{sec:grid}, and the Andreasen--Huge time interpolation with the delayed start (Section~\ref{sec:time}). The LP is solved by Clarabel \citep{Clarabel2024}. Times are single-threaded, on a laptop, the best of three runs. Appendix~\ref{sec:app-lp} also gives the results of improved LPs.

\subsection{Benchmark surfaces}
\begin{figure}[!htbp]
\centering
\includegraphics[width=0.95\textwidth]{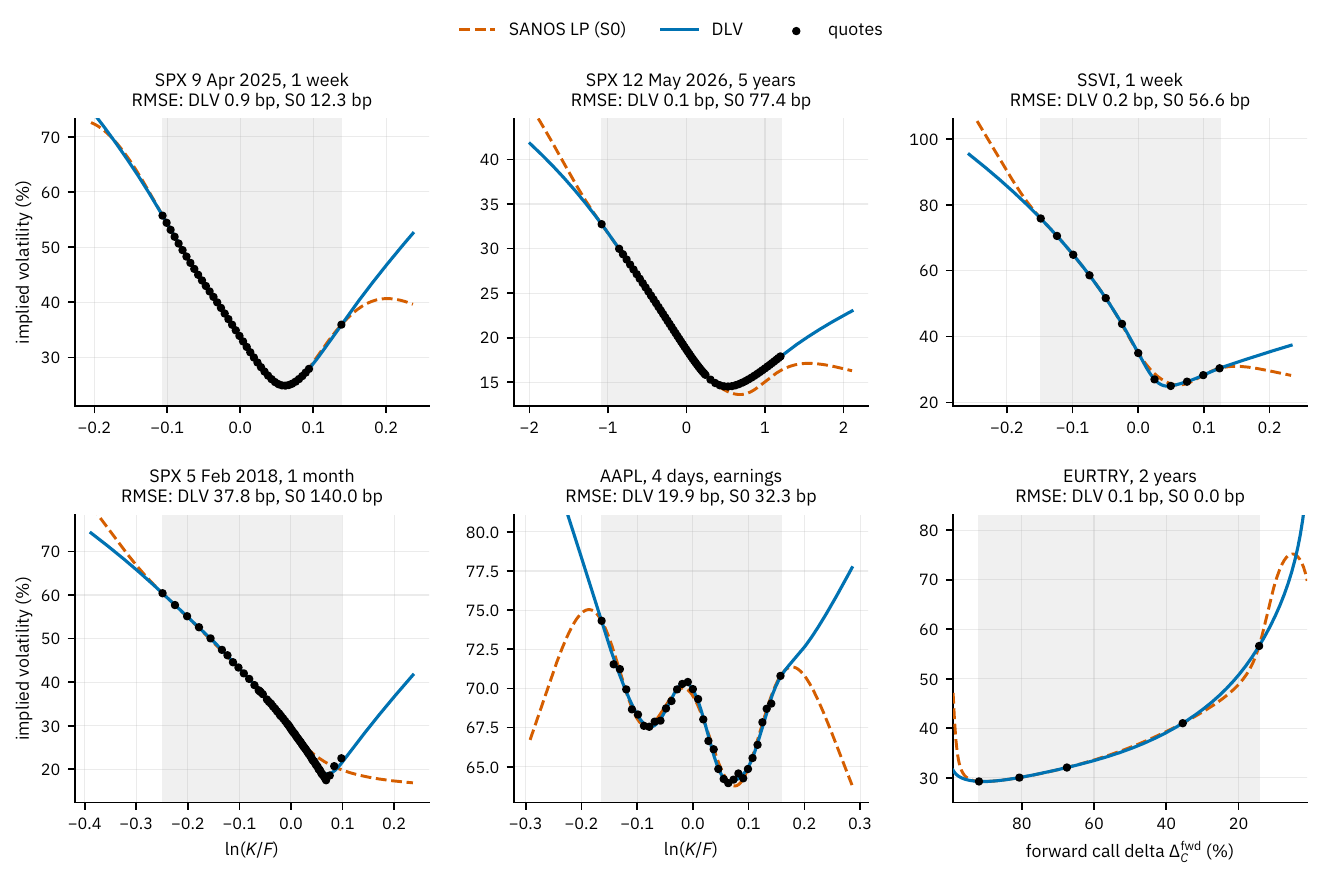}
\caption{Implied volatility of DLV and SANOS LP (S0) against market quotes on six smiles (SPX 9 Apr 2025 from the 2025 corpus and five benchmark surfaces from Table~\ref{tab:book}). The quoted range is shaded. The equity and SSVI panels extend by $40\%$ of the quoted span on each side in $\ln(K/F)$, while EURTRY is plotted in forward call delta $\Delta_C^{\mathrm{fwd}}\in[1\%,99\%]$ (reversed, from $10\Delta\text{P}$ to $10\Delta\text{C}$, following FX convention).}
\label{fig:smiles}
\end{figure}

Figure~\ref{fig:smiles} contrasts DLV and SANOS LP (S0) across six challenging smiles: short and five-year SPX, steep SSVI, the sharp turn of SPX on 5 February 2018, W-shaped AAPL earnings, and five-quote EURTRY (plotted in forward call delta following FX convention). They highlight each of S0's characteristic smile oddities: right-wing rollover toward the kernel floor beyond the quotes, inability to follow sharp curvature turns above the money (SSVI and 5 February 2018), downward wing hooks (AAPL), and between-quote sag plus extreme wing distortions past the 10-delta quotes (EURTRY). Table~\ref{tab:book} compares SANOS LP (S0) against DLV on eleven of the seventeen benchmark surfaces. DLV achieves lower RMSE than S0 on nine of them, and matches it within $0.1$\,bp on EURTRY. It trails slightly on SPX 12 May 2026, where raw calendar arbitrage in the long right wing limits any arbitrage-free fit (since DLV fits expiry by expiry, error accumulates at the long end whereas the joint LP spreads it across expiries). The other three 2026 surfaces have the same arbitrage and similar errors, $59$ to $76$\,bp for S0 and $62$ to $76$\,bp for DLV, and both methods fit SPX 2010, Vogt's slice and J\"ackel~I within $0.2$\,bp. Where S0's wide kernel ($\eta=0.25$) hits its variance floor (e.g. SPX 2024 and SSVI) DLV cuts RMSE from $7.4$ and $40.7$\,bp down to below $1$\,bp.

The sharpest contrast is outside the quotes: first-expiry DLV local volatility stays within $44\%$--$362\%$ in Table~\ref{tab:book}, whereas S0 exceeds $10^3\%$ on nine of the eleven surfaces (up to $3.7\times10^5\%$ on J\"ackel~II). On the four full 2026 SPX surfaces, DLV runs in $0.12$--$0.19$\,s versus $1.13$--$1.24$\,s for S0, while the repaired LPs of Appendix~\ref{sec:app-lp} take $1.23$--$7.76$\,s and still spike to $5.4\times10^3\%$ (S2+P) and $1.2\times10^6\%$ (S1+P, $\eta=0.05$) beyond the quotes. Every DLV surface has minimum calendar spread zero to machine precision ($-10^{-15}$).

\begin{table}[!htbp]
\centering
\caption{Benchmark surfaces comparing two calibration methods: published SANOS LP (S0) ($\eta=0.25$, SANOS time interpolation) vs.\ DLV ($\eta=0.05$, AH time interpolation), with $M$ expiries and $N^q$ quotes within $\pm3$ standard deviations (SPX 12 May 2026 contains raw calendar arbitrage in the long right wing). Reports IV RMSE and max error (bp), log-density TV, max first-expiry local volatility (\%) beyond quotes (quoted range extended by half its width per side), and calibration time (ms).}
\label{tab:book}
{\footnotesize\setlength{\tabcolsep}{3.5pt}\fitwidth{%
\begin{tabular}{l rr rr rr rr rr rr}
\toprule
& & & \multicolumn{2}{c}{RMSE} & \multicolumn{2}{c}{max} & \multicolumn{2}{c}{TV} & \multicolumn{2}{c}{LV beyond (\%)} & \multicolumn{2}{c}{ms}\\
\cmidrule(lr){4-5}\cmidrule(lr){6-7}\cmidrule(lr){8-9}\cmidrule(lr){10-11}\cmidrule(lr){12-13}
Data & $M$ & $N^q$ & S0 & DLV & S0 & DLV & S0 & DLV & S0 & DLV & S0 & DLV\\
\midrule
SPX 12 May 2026 & 17 & 917 & 79.4 & 82.5 & 322 & 424 & 11.4 & 10.7 & 2084 & 60 & 1190 & 125 \\
SPX Oct 2024 & 16 & 861 & 7.4 & 0.8 & 55 & 12 & 8.3 & 6.7 & 1136 & 55 & 613 & 49 \\
SSVI & 9 & 113 & 40.7 & 0.2 & 173 & 0 & 19.8 & 11.1 & 21261 & 147 & 82 & 22 \\
Kahal\'e & 10 & 94 & 7.8 & 3.6 & 46 & 14 & 7.1 & 12.2 & 38 & 51 & 52 & 12 \\
EURTRY & 3 & 15 & 0.0 & 0.1 & 0 & 0 & 8.4 & 4.2 & 5999 & 80 & 4 & 1 \\
AAPL 1.59y & 1 & 57 & 21.5 & 20.3 & 115 & 92 & 7.8 & 6.8 & 15405 & 242 & 8 & 2 \\
AAPL 4d & 1 & 33 & 32.3 & 19.9 & 85 & 41 & 13.2 & 17.6 & 67 & 114 & 3 & 0.3 \\
J\"ackel II & 1 & 11 & 16.4 & 8.8 & 54 & 22 & 14.3 & 14.7 & 366454 & 362 & 0.6 & 0.5 \\
SPX 5 Feb 2018 & 1 & 72 & 140.0 & 41.4 & 404 & 168 & 15.2 & 31.6 & 1114 & 129 & 18 & 4 \\
TSLA 1m & 1 & 53 & 21.1 & 16.6 & 110 & 70 & 8.0 & 28.6 & 156960 & 198 & 9 & 0.6 \\
SPXW 8d & 1 & 38 & 3.7 & 3.5 & 12 & 11 & 9.3 & 12.8 & 9521 & 44 & 5 & 0.6 \\
 
\bottomrule
\end{tabular}}}
\end{table}

\paragraph{Sensitivity to modeling choices.} Placing knots at each quote when quotes are sparse, testing the three starts \eqref{eqn:starts}, and adding the calendar penalty \eqref{eqn:calpen} cut RMSE on the sparse/tricky cases (SSVI, EURTRY, J\"ackel~I, Vogt, Kahal\'e) from $15$--$27$\,bp down to $0.02$--$3.6$\,bp. Raising $\eta$ to the per-expiry rule \eqref{eqn:etarule} degrades DLV accuracy across the board ($44$\,bp on SSVI, $6.8$\,bp on SPX 2024) because the wider kernel floor leaves less room to $X$. Replacing AH with SANOS time interpolation leaves expiry fits unchanged but increases wing local-volatility time variation at $\ln k=\pm0.10$ on eight of the nine multi-expiry surfaces (median $0.11$ vs.\ $0.07$).

\subsection{Listed option chains}\label{sec:chains}
We calibrate to the mid implied volatilities of five listed option chains: SPX, NDX, QQQ and ANT on 24 December 2026, and bitcoin on 23 December 2026. We keep the out-of-the-money options with a positive bid, a spread of at most half the mid price, and at least two days to expiry, within the cut \eqref{eqn:cut}. The forwards are implied from the quotes, and the volatilities of QQQ and ANT are those of the American prices. All quotes have the same weight, and the settings are those of the other data sets.

\begin{figure}[!htbp]
\centering
\includegraphics[width=\textwidth]{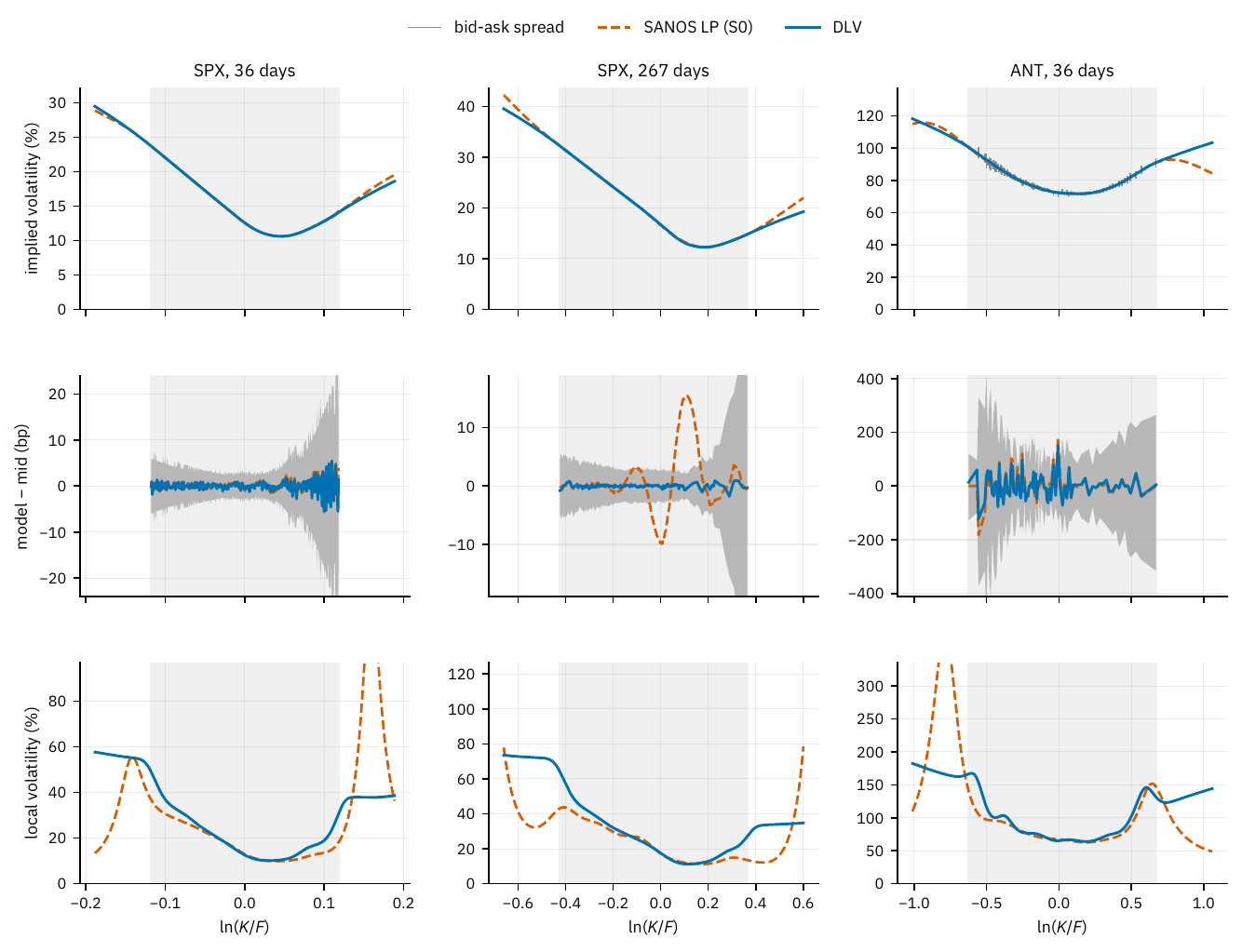}
\caption{Fits of listed option chains of 24 December 2026: implied volatility (top), difference to the mid against the bid--ask spread (middle), and Dupire local volatility at the left limit of the expiry (bottom, clipped). The quoted range is shaded. On SPX, $36$ days is typical of the short expiries, and $267$ days is the expiry where S0 misses the most quotes.}
\label{fig:chains}
\end{figure}

On the tight SPX quotes, DLV is within the spread on $99.9\%$ of the quotes, against $91.6\%$ for S0 (Table~\ref{tab:chains}). Almost all the misses of S0 are beyond $80$ days. They reach $37\%$ of the quotes at $267$ days, where S0 oscillates around the money (Figure~\ref{fig:chains}). On the other chains the spreads are wide, and both methods are within them on at least $98\%$ of the quotes. There, the accuracy of the fit does not separate the two. The local volatility of S0 still explodes beyond the quotes of the first expiry, except on ANT, and DLV takes at most $0.11$\,s, and is $7$ to $93$ times faster. The closer fit has a cost on noisy mid quotes: the log-density of DLV is rougher than that of S0 on all the chains but SPX.

\begin{table}[!htbp]
\centering
\caption{Listed option chains of December 2026: SANOS LP (S0) vs.\ DLV, with $M$ expiries, $N^q$ quotes within $\pm3$ standard deviations and their median bid--ask spread (bp). Percentage of the quotes fitted within the spread, IV RMSE to the mid and largest distance outside the spread (bp), log-density TV, max first-expiry local volatility (\%) beyond quotes (as in Table~\ref{tab:book}), and calibration time (s).}
\label{tab:chains}
{\footnotesize\setlength{\tabcolsep}{3.5pt}\fitwidth{%
\begin{tabular}{l rrr rr rr rr rr rr rr}
\toprule
& & & & \multicolumn{2}{c}{within (\%)} & \multicolumn{2}{c}{RMSE} & \multicolumn{2}{c}{max outside} & \multicolumn{2}{c}{TV} & \multicolumn{2}{c}{LV beyond (\%)} & \multicolumn{2}{c}{s}\\
\cmidrule(lr){5-6}\cmidrule(lr){7-8}\cmidrule(lr){9-10}\cmidrule(lr){11-12}\cmidrule(lr){13-14}\cmidrule(lr){15-16}
Data & $M$ & $N^q$ & spread & S0 & DLV & S0 & DLV & S0 & DLV & S0 & DLV & S0 & DLV & S0 & DLV\\
\midrule
SPX & 12 & 2320 & 7.5 & 91.6 & 99.9 & 2.6 & 0.9 & 13.2 & 2.3 & 9.8 & 8.6 & 7459 & 44 & 10.00 & 0.11 \\
NDX & 12 & 1512 & 65.7 & 99.6 & 100.0 & 6.3 & 5.9 & 2.8 & 0.0 & 6.9 & 9.4 & 11738 & 65 & 3.54 & 0.08 \\
QQQ & 12 & 1500 & 23.5 & 98.1 & 98.6 & 5.7 & 5.1 & 8.5 & 5.5 & 8.8 & 10.8 & 342 & 66 & 3.20 & 0.08 \\
ANT & 22 & 1074 & 220.3 & 98.9 & 99.3 & 39.4 & 35.5 & 53.0 & 22.3 & 6.2 & 12.8 & 135 & 188 & 0.60 & 0.09 \\
BTC & 9 & 349 & 115.8 & 100.0 & 100.0 & 13.7 & 11.4 & 0.0 & 0.0 & 9.1 & 13.0 & 3973 & 286 & 0.18 & 0.03 \\
 
\bottomrule
\end{tabular}}}
\end{table}

\subsection{SPX surfaces of 2025}\label{sec:corpus}
The $151$ clean SPX surfaces of 2025 test the robustness and the speed of the calibration over many dates, rather than its accuracy against the market, as the volatilities are preprocessed (Section~\ref{sec:setting}). Table~\ref{tab:corpus} compares SANOS LP (S0), the repaired LP S1+P of Appendix~\ref{sec:app-lp}, and DLV. The maximum RMSE of DLV over the $151$ dates is $5.4$\,bp. In the median, DLV fits seven times more closely than S0 ($0.72$ vs.\ $5.28$\,bp median RMSE) in one-tenth of the time ($0.06$ vs.\ $0.63$\,s), with the lowest local-volatility time variation ($0.070$, vs.\ $0.073$ for S0 and $0.103$ for the accuracy-matched S1+P). DLV also satisfies calendar monotonicity by construction to machine precision ($-2\times10^{-15}$), whereas the LP enforces it only up to the interior-point solver tolerance (at most $-1.6\times10^{-9}$ for S0). S1+P matches DLV's median RMSE ($0.73$\,bp) only at $64\times$ the runtime ($3.99$\,s) with larger max error ($10.9$ vs.\ $7.2$\,bp) and rougher time variation ($0.103$ vs.\ $0.070$). Using the uniform grid of Section~\ref{sec:grid} gives identical DLV accuracy at $5.7\times$ the cost.

\begin{table}[!htbp]
\centering
\caption{SPX surfaces of 2025 ($151$ dates, $\approx890$ quotes each within $\pm3$ standard deviations): SANOS LP (S0), repaired LP S1+P of Appendix~\ref{sec:app-lp}, and DLV. Median and $90\%$ quantile of RMSE (bp), median max error (bp), log-density TV, density maxima, local-volatility time variation (per year), and median time (s).}
\label{tab:corpus}
{\footnotesize\fitwidth{\begin{tabular}{l r rr r r r r r}
\toprule
& & \multicolumn{2}{c}{RMSE} & & & & & \\
\cmidrule(lr){3-4}
Configuration & dates & median & q90 & max & TV & maxima & LV time & s\\
\midrule
SANOS LP (S0) & 151 & 5.28 & 11.65 & 46.4 & 7.32 & 15 & 0.073 & 0.63 \\
LP, S1+P ($\eta=0.05$) & 151 & 0.73 & 1.48 & 10.9 & 5.56 & 12 & 0.103 & 3.99 \\
DLV ($\eta=0.05$) & 151 & 0.72 & 1.37 & 7.2 & 6.63 & 13 & 0.070 & 0.06 \\
 
\bottomrule
\end{tabular}}}
\end{table}

\section{Conclusion}\label{sec:conclusion}
Calibrating SANOS using a discrete local-volatility framework, with one implicit Fokker--Planck step per expiry and the lognormal kernel embedded in the pricing loop, reduces the calibration to an unconstrained least-squares problem involving only a few parameters per expiry. Solved by Levenberg--Marquardt with an analytic Jacobian reusing the tridiagonal Thomas factorization, it fits $99.9\%$ of the quotes of a listed SPX option chain within the bid--ask spread, against $91.6\%$ for the published SANOS LP, and is $7$ to $93$ times faster on the five chains, while remaining arbitrage-free by construction. A single fixed graded grid over $\pm12$ standard deviations per expiry avoids regridding bias and keeps grid spacing below the kernel width without needing thousands of uniform nodes, and a narrow kernel ($\eta=0.05$) lets the discrete local volatility drive the smile. Between expiries, Andreasen--Huge time interpolation with delayed start avoids both the wing tail mismatch of SANOS mixture interpolation and the first-interval Dirac comb, yielding smooth local volatilities and well-behaved spot gammas without artificial caps. 

Two practical caveats remain. First, where quotes contain calendar arbitrage, the expiry-by-expiry fit accumulates error at the long end. A warm-started joint Gauss--Newton refinement is a natural unconstrained remedy. Second, the delayed start enforces a flat smile on $[0,t^\star]$ ($t^\star=\eta_1T_1$), which becomes noticeable when very short-dated options are queried below a long first expiry $T_1$. With $\eta=0.05$, $t^\star$ exceeds one day once $T_1$ exceeds about three weeks, and the smiles of one-day options are then no longer realistic. A synthetic first expiry of a few days, with the implied total variance of the first expiry scaled in time, $\wm(t,y)=(t/T_1)\,\wm_1(y)$, a smaller $\eta_1$ with a grid refined accordingly, or multi-step AH diffusion on $(0,T_1]$ are possible remedies.

\section*{Acknowledgements}
Hans Buehler's enthusiasm for SANOS at the University of Oxford motivated this work. He also first pointed out the discrete local volatility approach when reviewing an earlier draft, though its full significance only became clear after a discussion with Fabrice Desch\^atres. Claude (Anthropic) and Gemini (Google) assisted with the code and text under the direction of the author.

\bibliographystyle{rAMF}
\bibliography{sanos_dlv}

\appendix
\section{Proofs of arbitrage-freeness and monotonicity}\label{sec:app-proof}
\subsection*{Proof of Proposition~\ref{prop:arb}}
\begin{proof}
$A_j$ is tridiagonal, diagonally dominant, with positive diagonal and nonpositive off-diagonals on any grid (as $\frac{h}{2}\coth\frac{h}{2}>\frac{h}{2}$): it is an $M$-matrix with $A_j^{-1}\geq0$. Since $A_j\bm1=\bm1$ and $A_j\bm x=\bm x$, each row of $A_j^{-1}$ is a probability measure on the grid with mean $x^i$. Hence $q_j=A_j^{-\T}\bar q_{j-1}$ is nonnegative with sum one and mean one, and writing $\bm g_k=\bigl((x_j^i-k)^+\bigr)_i$, Jensen's inequality gives $\sum_iq_j^i(x_j^i-k)^+=\sum_i\bar q_{j-1}^i(A_j^{-1}\bm g_k)_i\geq\sum_i\bar q_{j-1}^i(x_j^i-k)^+$. Under $x_j^1\leq x_{j-1}^1$ and $x_j^{N_j}\geq x_{j-1}^{N_{j-1}}$, $L_j$ is a mean-preserving spread, so $q_j$ dominates $q_{j-1}$ in convex order. Convexity of $x\mapsto\Bl(x,k,w)$ and monotonicity in $w$ then give $c_j(k)=M_j(k;w_j)\geq M_j(k;w_{j-1})\geq c_{j-1}(k)$, and each slice is a mean-one lognormal mixture, free of butterfly arbitrage.
\end{proof}

\subsection*{Global calendar-spread monotonicity}\label{sec:lemma-proof}
\begin{lemma}\label{lem:global-mono}
Assume that for every $j\geq 1$, $x_j^1\leq x_{j-1}^1$, $x_j^{N_j}\geq x_{j-1}^{N_{j-1}}$, $\sigma_j\geq 0$, and $w(t)$ is continuous, piecewise $C^1$, and non-decreasing on $[0,T_M]$ with $w(T_j)=w_j$. Then for every $k>0$, $c(t,k)$ in \eqref{eqn:ahstep} is globally non-decreasing in $t$ on $[0,T_M]$, and continuous at $T_{j-1}$ for all $k>0$ if and only if every node of grid $j-1$ with $q_{j-1}^i>0$ also belongs to grid $j$.
\end{lemma}

\begin{proof}
On $(T_{j-1},T_j]$, differentiating $A(t)\bm c(t)=\bar{\bm c}_{j-1}$ with $A(t)=I-\tau(t)G_j$ gives $\partial_t\bm c=\tau'(t)A(t)^{-1}G_j\bm c(t)$. Since $\bm c(t)$ is convex on the grid (Proposition~\ref{prop:arb}), $G_j\bm c(t)\geq0$, $A(t)^{-1}\geq0$, and $\tau'(t)\geq0$, so $\partial_t\bm c\geq0$. By $A(t)\mathbf C=\mathbf C A(t)^\T$, $\sum_i\partial_tq^i(t)(x_j^i-k)^+\geq0$ for all $k\in\mathbb R$ (and $\sum_i\partial_tq^i=\sum_i\partial_tq^ix_j^i=0$). Approximating the convex map $x\mapsto\Bl(x,k,w(t))$ by nonnegative combinations of call payoffs and an affine function shows $\sum_i\partial_tq^i(t)\Bl(x_j^i,k,w(t))\geq0$. The vega term $w'(t)\sum_iq^i(t)\partial_w\Bl(x_j^i,k,w(t))\geq0$ as well, so $\partial_tc(t,k)\geq0$.

At $T_{j-1}$, $\bar q_{j-1}=L_jq_{j-1}$ is a mean-preserving spread of $q_{j-1}$, so Jensen's inequality gives $c(T_{j-1}^+,k)\geq c(T_{j-1}^-,k)$, with equality for all $k>0$ if and only if $w_{j-1}=0$ or no positive weight is split across distinct nodes.
\end{proof}

\subsection*{Continuity and monotonicity of the AH delayed start}\label{sec:app-delayed}
On $[0,t^\star]$ ($t^\star=\eta_1T_1$), \eqref{eqn:delayed} gives $c(t,k)=\Bl(1,k,w_1t/t^\star)$, which starts at $(1-k)^+$, satisfies $\partial_tc=\frac{w_1}{t^\star}\partial_w\Bl>0$ with flat Dupire variance $\sigma_D^2=w_1/t^\star=\wm_1(0)/T_1$, and reaches $\Bl(1,k,w_1)$ at $t^\star$. On $(t^\star,T_1]$, writing $\tilde G_1=(T_1/(T_1-t^\star))\,G_1$ shows $(I-\tau(t)G_1)^\T q=\bm e_{i_0}$ is simply the AH step $(I-(t-t^\star)\tilde G_1)^\T q=\bm e_{i_0}$ with rescaled volatility $\tilde\sigma_1=\sigma_1\sqrt{T_1/(T_1-t^\star)}$ and constant kernel $w_1$. As $t\downarrow t^\star$ ($\tau\downarrow0$), $q(t)=\bm e_{i_0}+\tau G_1^\T\bm e_{i_0}+O(\tau^2)\to\bm e_{i_0}$, so $c(t^{\star+},k)=\Bl(1,k,w_1)=c(t^{\star-},k)$ (requiring $x^{i_0}=1$), and $q(T_1)=q_1$. Monotonicity on $(t^\star,T_1]$ follows from Lemma~\ref{lem:global-mono}. At $t^{\star+}$, $\partial_tc(t^{\star+},k)=\tau'\sum_{i=i_0-1}^{i_0+1}(G_1^\T\bm e_{i_0})_i\Bl(x^i,k,w_1)$, so $\sigma_D$ jumps cleanly from $\sqrt{\wm_1(0)/T_1}$ to $\approx\tilde\sigma_1(1)$ while prices remain continuous.

\section{The SANOS linear program and its fixes}\label{sec:app-lp}
We summarize the published LP calibration of \citet{SANOS2026} (S0) and three targeted fixes studied alongside DLV.

\paragraph{S0 (SANOS as published).}
With $B_j$ in \eqref{eqn:Bj} and Black vegas $\nu_{jl}$, S0 fits all expiry weights $q_j\in\mathbb R^{N_j}$ jointly by solving
\begin{equation}
\min_{q,e}\ \sum_{j,l}\frac{e_{jl}}{\nu_{jl}}\quad\text{s.t.}\quad e_{jl}\geq\pm\left(B_jq_j-c^{\mathrm{mkt}}_j\right)_l\,,\quad q_j\geq0\,,\quad\bm1^\T q_j=1\,,\quad\bm x_j^\T q_j=1\,,\label{eqn:lp}
\end{equation}
subject to the convex-order constraints ($j\geq2$) at every node $x_j^{i'}$ of grid $j$,
\begin{equation}
\sum_iq_j^i\left(x_j^i-x_j^{i'}\right)^+\geq\sum_iq_{j-1}^i\left(x_{j-1}^i-x_j^{i'}\right)^+\,,\label{eqn:lpcal}
\end{equation}
with $w_j=0.25\,\wm_j(0)$ and a ridge $10^{-6}\|q\|^2$, solved via Clarabel \citep{Clarabel2024} (tolerance $10^{-10}$). Nodes are placed at the quoted strikes and $1$, filling gaps larger than $\frac12\sqrt{w_j}$ in $\ln k$, plus two steps beyond outer quotes and geometrically growing tail nodes (factor $1.25$) to common bounds $\min(0.005,k_{\min}/4)$ and $\max(20,4k_{\max})$.

\begin{figure}[!htbp]
\centering
\includegraphics[width=\textwidth]{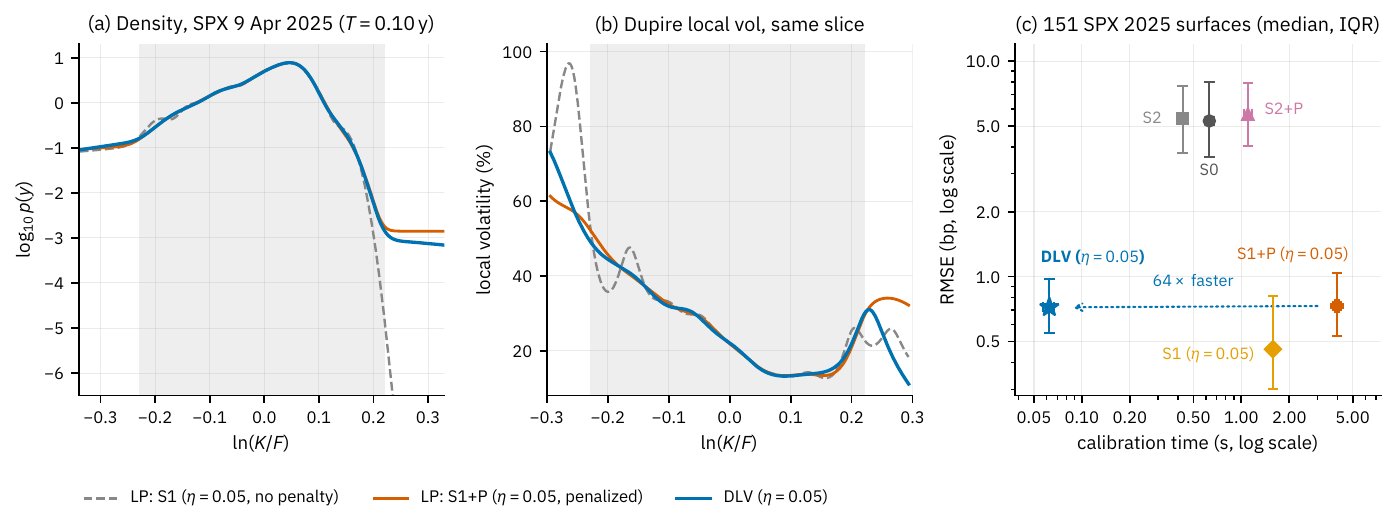}
\caption{LP fixes compared with DLV ($\eta=0.05$). (a--b) Implied density $\log_{10}p(y)$ and Dupire local volatility on SPX 9 Apr 2025 ($T=0.10$\,y, quoted range shaded): the unpenalized LP (S1) has wing holes and strong local-volatility oscillations. Adding the roughness penalty (S1+P) smooths them, whereas DLV is smooth without a penalty on the density. (c) Median RMSE vs.\ calibration time (with interquartile ranges) across the $151$ SPX surfaces of 2025: reaching DLV accuracy requires S1+P at $64\times$ the cost.}
\label{fig:ladder}
\end{figure}

\paragraph{Fixes (S1, S2, P).}
Three flaws require progressive remedies (Figure~\ref{fig:ladder}):
\begin{enumerate}
\item \textbf{S1 (kernel grid):} sparse quotes leave gaps too wide for narrow short kernels. S1 uses a uniform log-strike grid of step $\frac12\sqrt{w_j}$ over $\pm6\sqrt{\wm_j(0)}$ (extended past quotes by $\sqrt{w_j}$), keeping S0's tail nodes.
\item \textbf{S2 (per-expiry $\eta_j$):} because $w_j$ floors implied variance, $\eta=0.25$ misses low-vol long right wings. S2 sets
\begin{equation}
\eta_j=\min\!\left(0.25,\ \frac{\min_l(\sigma^{\mathrm{mkt}}_{jl})^2}{2\,\wm_j(0)/T_j}\right),\qquad w_j\leftarrow\min(w_j,w_{j+1})\quad(j=M-1,\ldots,1)\,.\label{eqn:etarule}
\end{equation}
\item \textbf{P (roughness penalty):} to damp noise and lumps beyond outer quotes, we add $\lambda_{\mathrm{LP}}N^q_j\sum_i|\ell'_{i+1/2}-\ell'_{i-1/2}|$ ($\lambda_{\mathrm{LP}}=10^{-6}$) to \eqref{eqn:lp}, where $g_i=q_j^i\sqrt{\wm_j(0)}/\Delta y_i$ is the discrete standardized log-moneyness density at node $y_i=\ln x_j^i$ and $\ell'_{i+1/2}=(g_{i+1}-g_i)/\bigl[((y_{i+1}-y_i)/\sqrt{\wm_j(0)})\,g_{\mathrm{ref}}(x_{i+1/2})\bigr]$ linearizes the slope of $\ln g$ at midpoint $x_{i+1/2}=e^{(y_i+y_{i+1})/2}$ around an initial unpenalized reference density $g_{\mathrm{ref}}$ (floored at $10^{-6}\max g_{\mathrm{ref}}$). This keeps the problem linear but doubles the number of LP solves.
\end{enumerate}

\paragraph{Comparison with DLV.}
Figure~\ref{fig:ladder}c compares the repaired LPs with S0 and DLV on the $151$ SPX surfaces of 2025. S2+P stays at a median RMSE of $5.7$\,bp because $\eta_j$ stays high, and S1 alone fits within $0.5$\,bp but with a rough density ($\mathrm{TV}=20.4$, $27$ maxima). S2+P improves on S0 across several benchmark surfaces, yet still misses cases where \eqref{eqn:etarule} keeps $\eta_j=0.25$ (SSVI, SPX 2024, AAPL earnings). Lowering the LP kernel to $\eta=0.05$ (S1+P) matches DLV's accuracy on clean surfaces and also beats expiry-by-expiry DLV on the arbitrage-contaminated 2026 surfaces ($35$--$52$ vs.\ $62$--$83$\,bp) via joint fitting. Its calibration time is however $4.0$\,s median on the 2025 corpus ($64\times$ slower than DLV) and $5.2$--$7.8$\,s on 2026 ($38$--$44\times$ slower) due to dense constraints \eqref{eqn:lpcal} and two solves, while its local volatility beyond the quotes still spikes to $10^3$--$10^6\%$.

\end{document}